\pdfoutput=1
\documentclass[aps,prd,superscriptaddress,amsmath,amssymb,nofootinbib,nobibnotes,onecolumn,preprintnumbers]{revtex4-2}
\usepackage{graphicx}
\usepackage{booktabs}
\usepackage{xcolor}
\usepackage[colorlinks=true,allcolors=blue]{hyperref}

\def\s{{\rm s}}
\def\cm{{\rm cm}}
\def\kpc{{\rm kpc}}
\def\gev{{\rm GeV}}

\def\be{\begin{equation}}
\def\ee{\end{equation}}
\def\bea{\begin{eqnarray}}
\def\eea{\end{eqnarray}}

\providecommand{\physrep}{Phys. Rep.}

\defcitealias{Baxter:2021tui}{BCK}
\newcommand{\BCK}{\citetalias{Baxter:2021tui}}

\begin{document}

\title{Probing the Diffuse Gamma-Ray Background with Neural Posterior Estimation and AEGIS }

\author{Ian DSouza}
\affiliation{School of Physical and Chemical Sciences, University of Canterbury, Private Bag 4800, Christchurch 8140, New Zealand}

\author{Katharena Christy}
\affiliation{Department of Physics and Astronomy, University of Hawai'i, Honolulu, HI 96822, USA}

\author{Eric J. Baxter}
\affiliation{Institute for Astronomy, University of Hawai'i, 2680 Woodlawn Drive, Honolulu, HI 96822, USA}

\author{Chris Gordon}
\affiliation{School of Physical and Chemical Sciences, University of Canterbury, Private Bag 4800, Christchurch 8140, New Zealand}

\author{Jason Kumar}
\affiliation{Department of Physics and Astronomy, University of Hawai'i, Honolulu, HI 96822, USA}

\begin{abstract}
We present a mock analysis of the diffuse gamma-ray background (DGRB) using neural posterior estimation (NPE), a
form of simulation-based inference.  The aim is to separate the contribution of unresolved point sources, here dark
matter annihilation in Milky Way subhalos, from Poisson-distributed emission, including when the two have similar
spectra.  To generate the simulated data used to train and test the networks, we introduce \texttt{AEGIS}, the
Astrophysical Event Generator for Integration with Simulation-based inference.  Using histograms of the photon counts
in pixels, binned in energy, NPE recovers the input parameters, and its credible regions have coverage consistent
with the expected levels.  Energy information reduces the posterior widths by a factor of about 3 when the dark
matter and background spectra differ, and by more than 20\% when they are similar.  In the latter case, a previous
analysis using approximate Bayesian computation (ABC) found no improvement from adding energy information.  When the dark
matter mass is also inferred, NPE constrains the dark matter normalization and mass about 6 times more tightly than
ABC did for a similar mock setup.
\end{abstract}

\maketitle

\section{Introduction}

A wide variety of sources contribute to the diffuse gamma-ray background (DGRB).  The spectrum of the 
isotropic component of this emission has been measured by the Fermi Large Area Telescope 
(Fermi-LAT)~\cite{Fermi-LAT:2009ihh} between 100~MeV and 820~GeV~\cite{Fermi-LAT:2014ryh}.  Beyond 
diffuse emission by standard astrophysical processes within the Milky Way (MW), there are extragalactic contributions 
which include emission from unresolved blazars, misaligned active galactic nuclei (mAGNs), and star-forming 
galaxies (SFGs).  Moreover, there may be diffuse emission from beyond-the-Standard-Model processes, 
such as dark matter annihilation, both Galactic and extragalactic.  The precise contribution of each of these sources 
to the DGRB is unknown and has been a very active topic of research~\cite{Harding:2012,Linden:2016fdd,Roth:2021,Blanco:2021icw} (for a review, see~\cite{Fornasa:2015}).  
Although SFGs likely dominate the extragalactic contribution to the DGRB~\cite{Roth:2021}, 
mAGNs and other sources  may provide a significant contribution~\cite{Blanco:2021icw}.  
The contribution from dark matter annihilation is difficult to quantify.
An understanding of the source composition of the DGRB can thus impact not only our understanding of astrophysics, but also our understanding of physics beyond the Standard Model.

The various sources which can contribute to the DGRB have different redshift distributions, and produce 
photons with different energy and angular distributions.  
If the sources of the DGRB are truly diffuse, then the number of photons in each pixel of the sky map will be
Poisson-distributed.
In contrast, point sources which are sufficiently bright and nearby, though below the threshold for detection, 
may cause non-Poisson statistical fluctuations in the photon count, driven by fluctuations in the 
number of such unresolved sources along any line of sight~\cite{Lee:2009,Baxter:2010}.  
Likelihood-based analyses of these photon-count statistics, such as pixel-count 
statistics~\cite{Malyshev:2011zi,Zechlin:2015wdz} and non-Poissonian template 
fitting~\cite{Lee:2014mza,Mishra-Sharma:2016gis}, have been applied to Fermi-LAT data to characterize 
populations of point sources below the detection threshold.  
However, these non-Poisson fluctuations make the computation of an exact likelihood that uses the 
full energy and angular information in the gamma-ray data computationally 
intractable, because the photons would have to be divided in every possible way among the sources that could have
produced them (see, for example, Baxter, Christy \& Kumar~\cite{Baxter:2021tui}, hereafter \BCK).  
Simulation-based inference (SBI)~\cite{Cranmer:2019eaq}, which does not require an explicit likelihood, 
has therefore been applied to the DGRB (\BCK), to high-latitude Fermi-LAT data~\cite{Eckner:2025waa}, and to the Galactic Center gamma-ray
excess~\cite{Christy:2020khq,Mishra-Sharma:2021oxe,List:2025qbx}.  A necessary input for SBI is the generation of 
large amounts of simulated mock data, which can be used, for example, to train a neural network.  In this work, we introduce \texttt{AEGIS}, the Astrophysical Event 
Generator for Integration with Simulation-based inference.\footnote{\texttt{AEGIS} is publicly available at \url{https://github.com/Chri3448/AEGIS}, where it continues to be developed.
The version used in this work, together with the analysis scripts that incorporate \texttt{AEGIS} into the full SBI pipeline, will be made publicly available upon publication.} Given a description of the various gamma-ray source populations, this tool generates simulated gamma-ray data, including the effects of 
redshift and of the energy and angular resolution of an instrument such as Fermi-LAT.

As an application of this tool, we perform a mock analysis in which the DGRB is taken to arise from two 
source populations: Poisson emission from truly diffuse sources, and non-Poisson emission from 
dark matter annihilation within a population of MW subhalos.  In this mock analysis, 
we will essentially combine the emission from extragalactic sources and from truly diffuse emission 
within the MW into a single Poisson-distributed photon flux, and attempt to isolate the presence  
of additional non-Poisson-distributed photon counts produced from the MW subhalo population.  Nearby unresolved extragalactic gamma-ray point sources can also cause non-Poisson fluctuations in the 
photon count.  However, since MW subhalos are much closer than any extragalactic sources, they have the potential 
to yield more pronounced non-Poisson fluctuations, and are thus a particularly interesting target for 
this mock analysis.  A future application of these techniques will be to a full analysis of the 
DGRB in which all of its unresolved point source classes, including extragalactic sources, are fully 
modeled.

When analyzing the composition of non-Poisson-distributed photon data, a key advantage of SBI is in 
fully utilizing energy and angular information.  Fully using this information within the framework 
of a likelihood is computationally intractable, because of the combinatoric complexity of partitioning 
all of the photons among all of the sources which could have produced them.  
This is particularly true when 
the distributions of counts in different energy bins are correlated (since a fluctuation 
in the number of sources along the line of sight can produce 
correlated non-Poisson fluctuations in the photon counts in multiple energy bins).  We will be 
particularly interested in determining by how much our constraints on the composition of 
the DGRB can be improved by including energy information using SBI.

The simulated data produced by \texttt{AEGIS} can be interfaced with a variety of SBI architectures.  In this 
work, we use neural posterior estimation (NPE)~\cite{Papamakarios:2016ctj}.  In NPE, a neural network is trained on a large set of
simulated data sets, each paired with the model parameters used to generate it (drawn from the prior).
From this training, the network learns a conditional density estimator that approximates the posterior
distribution of the parameters given any observed data set, so the posterior for a new test data set can be
obtained without running further simulations.
NPE has previously been applied to Fermi-LAT data of the Galactic Center gamma-ray
excess~\cite{Mishra-Sharma:2021oxe}, and to photon-level simulations of it~\cite{Christy:2020khq}.  Here we apply it to the DGRB, and we test the bias and the coverage (how often the credible regions contain the true parameter values) of the estimated
posteriors using many independent mock data sets.  We will compare the performance of NPE to a previous 
study, \BCK, in which a similar mock analysis was performed using a different SBI architecture, 
namely approximate Bayesian computation (ABC).  
A limitation of ABC is the very large amount of simulated data which must be generated in order for 
the estimate of the posterior distribution to converge to the actual posterior. 
We will find that NPE can recover the test model with greater 
precision than ABC with realistic computational resources.

A particular scenario we will be interested in studying is the case in which the photon spectra 
produced by two different source classes are very similar.  How much can we gain from using energy 
information, if the two source classes produce photons with (nearly) the same energy spectrum?  In \BCK, it was found that when the dark matter annihilation photon 
spectrum was very similar to that of the truly diffuse background, the posterior estimated 
from ABC using energy information provided no improvement over the posterior obtained without 
energy information, and in fact was slightly less constraining.  
In ABC, each data set is compressed into a summary statistic, which in \BCK{} was a histogram of the photon
counts in pixels.  Adding energy information makes this histogram much larger.  With the number of simulations
that could practically be generated, the benefit of the extra information was outweighed by the difficulty of
adequately sampling such a large summary statistic (the ``curse of dimensionality'').
We will see that, in the same scenario,  
NPE can produce more precise unbiased 
constraints on the source composition, utilizing correlations in the non-Poisson fluctuations 
in different energy bins.

The plan of this paper is as follows.  In Sec.~\ref{sec:AEGIS}, we describe the method by 
which \texttt{AEGIS} generates simulated gamma-ray data.  In Sec.~\ref{sec:DGRB}, we will 
describe our use of NPE with simulated data produced by \texttt{AEGIS} 
to perform a mock analysis of the DGRB.  We describe our results in Sec.~\ref{sec:Results}, and 
conclude in Sec.~\ref{sec:Conclusion}.

\section{Generating Simulated Data with \texttt{AEGIS}}
\label{sec:AEGIS}

The central features of \texttt{AEGIS} are the generation of point sources, and the generation of photons
produced by each point source.  Of course, the actual number of point sources which are capable of producing
photons is extremely large, and individually modeling each source would be impossible. 
However,
it is not necessary to model every possible source, since the number of photons observed by any particular
instrument is finite and tractable.  It is important to individually model the sources which have a reasonable
probability of producing more than 
one detected photon,
since the probability distribution of these photons will be non-Poisson,
driven by fluctuations in the number of sources.  On the other hand, sources which are sufficiently faint
that they are unlikely to produce more than one photon can be treated in the aggregate as contributing to a ``truly
diffuse'' background flux, with the resulting photons being drawn from a Poisson distribution.
The dividing line is set by a user-specified threshold, $\epsilon$: \texttt{AEGIS} individually generates every source
whose expected number of detected photons exceeds $\epsilon$, with this expectation evaluated conservatively, at the
closest possible distance to Earth and at the maximum exposure of the instrument.  Sources below this threshold are
assumed to produce at most one detected photon.  The choice of $\epsilon$ determines how \texttt{AEGIS} balances the
need for computational efficiency against the need to correctly model even mildly non-Poisson tails in the photon
distribution. In this article, \(\epsilon = 10^{-3}\) is used.

Written in Python and optimized with NumPy arrays~\cite{Harris:2020numpy}, \texttt{AEGIS} 
handles spatial distributions of source populations with spherical, cylindrical, and Cartesian symmetries. Different central locations and relative rotations of these distributions can be set through the use of multiple \texttt{AEGIS} objects. Arbitrary distributions are handled through energy-dependent HEALPix maps~\cite{Gorski:2004by,Zonca:2019healpy}. Any source where the flux from a given HEALPix pixel and energy bin can be approximated as Poisson can be modeled in this way.

The basic pathway by which \texttt{AEGIS} generates photons is as follows:
\begin{enumerate}
\item{For each class of sources, randomly generate the sources whose expected number of detected photons in the
energy band of interest exceeds $\epsilon$, using a source distribution function specified by the user.  This
expected number accounts for the redshifting of photons between emission and arrival at Earth.  Each randomly
generated source has a location, a luminosity in the energy band of interest, and a spectrum
that is drawn from a distribution specified by the user.}
\item{For each generated source, randomly draw the number of photons that reach the detector from a Poisson
distribution, and then draw the energies of the photons from the appropriate spectrum.  For an extragalactic
source, the spectrum is adjusted to account for redshifting. 
In determining the expected number of
photons to draw, \texttt{AEGIS} assumes the maximum exposure of the detector, regardless of the direction of the
source.}
\item{Compute the differential photon flux from truly diffuse photon sources (the distribution of which is provided
by the user), as well as from all point sources below the threshold $\epsilon$, whose photons can collectively be
approximated as Poisson-distributed.  This differential photon flux accounts for the redshifting of photons from such
faint sources.}
\item{Randomly generate the energies and directions of the photons arising from this differential photon flux, with
the number of photons drawn from a Poisson distribution.}
\item{Some photons are then removed to account for the
fact that the effective area of the detector (which depends on energy and orientation of the instrument)
may be lower than the maximum exposure assumed in step~2.  The energies and directions of the remaining
photons are then modified to account for the energy dispersion and point spread function of the instrument.}
\item{The output of \texttt{AEGIS} is the final list of photon energies and directions.}
\end{enumerate}
This output can then be used for training a machine learning algorithm.
The \texttt{AEGIS} repository includes an introductory Jupyter notebook that shows how to run each of these steps.

\section{Application to the DGRB with Neural Posterior Estimation}
\label{sec:DGRB}

As a simple illustration of \texttt{AEGIS}, we will apply it to the problem of 
determining the sources of the DGRB.  We will use \texttt{AEGIS} to 
produce mock data for use in training a neural network using NPE.  We will then 
analyze mock data to determine if NPE provides an improvement over 
ABC, which has previously been used to address this
problem in \BCK.  

In \BCK, ABC was used in a simplified mock data analysis of the DGRB, in which the 
DGRB was assumed to arise from only two source classes: from a Poisson-distributed differential flux and 
from dark matter annihilation within subhalos of the MW.  The Poisson-distributed flux included 
contributions from unresolved extragalactic sources as well as from diffuse emission from within the MW at 
high latitude.   
In particular, it was assumed that the dominant source of non-Poisson-distributed photons 
was MW dark matter subhalos, with the non-Poisson tail arising from fluctuations in the number 
of subhalos along the line of sight.  
It was assumed that photons from unresolved extragalactic point sources could be 
well-approximated as Poisson-distributed.

Because of the non-Poisson tail in the photon distribution, 
computing the exact likelihood of the data (including the energy of the 
photons) was computationally intractable.  
Instead, ABC was used to estimate the posterior of the 
source class normalizations, using as a summary statistic the counts--energy histogram (that is, in each energy bin, it is a 
histogram of the number of pixels for which the photon count lies within each count bin).

As noted in the introduction, ABC can require a very large amount of simulated data to estimate the posterior
accurately.  In \BCK, when the dark matter annihilation spectrum was similar to that of the Poisson-distributed
background, the ABC posterior obtained using the counts--energy histogram was slightly less constraining than that
obtained using only the counts-only histogram (that is, the histogram of the number of pixels for which the photon
count lies within each count bin, with no energy dependence).  The likely reason is that the counts--energy histogram
is a much higher-dimensional summary statistic than the counts-only histogram, and consequently more difficult to 
adequately sample with fixed computational resources.
We will see if NPE can provide an improvement over ABC in this regard.

Note that we have chosen a particularly simple set of sources of the DGRB, for the purpose of this 
mock data analysis.  In particular, we have not separately modeled several classes of point sources  
which are expected to contribute to the 
DGRB, such as unresolved blazars, mAGNs, and SFGs.  Instead, their contribution is subsumed into the Poisson-distributed flux.  As a result, this simple scenario will not 
be able to utilize the non-Poisson tails of the photon distributions which will arise from nearby 
extragalactic point sources 
which are somewhat below the detection threshold.  However, we will use this simple description as a way to make 
a direct comparison between NPE and ABC, which was studied using similar simplifications in \BCK.
This will also serve as a simple example of the implementation of \texttt{AEGIS}.

\subsection{Dark matter subhalo distribution}
\label{sec:Dark_Matter_Subhalo_Distribution}

We assume that the spatial distribution of subhalos is proportional to the density
of the smooth component of the MW halo, which is taken to be of the Navarro-Frenk-White
form~\cite{Navarro:1995iw,Navarro:1996gj}.
We take the subhalo mass function to be~\cite{Springel_2008}
\begin{equation}
\label{eq:mass_func}
\frac{d^2 N(r)}{dM dV} = A \frac{(M/M_\odot)^{-\beta}}
{\tilde r (1+\tilde r)^2} ,
\end{equation}
where $N$ is the number of subhalos, $M$ is the subhalo mass, $V$ is volume, $r$ is the Galactocentric distance, $\tilde r \equiv r/r_s$, $r_s = 21~\kpc$ is the scale radius of the MW halo,
$A = 1.2 \times 10^4 \, M_\odot^{-1} \kpc^{-3}$, and $\beta = 1.9$. 
We assume that the Sun is at a Galactocentric distance \(r_{\odot} = 8.5~\kpc\). As we discuss in Sec.~\ref{sec:Results}, for our analyses, we will assume that the distribution of 
subhalos along every line of sight is the same as would be found along a line of sight $40^\circ$ 
from the Galactic Center (GC), to compare our results to \BCK.

We further assume that the mass function goes to zero for $M < M_{\rm min}$, where $M_{\rm min}$ is the minimum
subhalo mass.
The minimum subhalo mass is unknown, but is predicted to be as low as $10^{-9}\,M_{\odot}$ in some cold dark matter models (see, for example, Ref.~\cite{Martinez:2009}).  However, such microhalos will not necessarily survive to the present day, particularly within the MW environment~\cite{Zhao:2007}.
Here we will set $M_{\rm min} = 1\,M_{\odot}$.
As in \BCK, we impose no upper limit on the subhalo mass.

Following Ref.~\cite{Koushiappas:2010}, we take the expected annihilation luminosity of a subhalo to be 
\begin{eqnarray}
\langle \ln \left( L_{\rm sh}
/ \s^{-1} \right) \rangle &=&
77.4 + 
 0.87 \ln (M / 10^5 M_\odot) 
-0.23 \ln (r / 50\,\kpc) 
+ \ln \left(\frac{8\pi \Phi_{PP}}{10^{-28} \cm^3 \s^{-1} 
\gev^{-2}} \right),
\end{eqnarray}
where the particle physics factor is
\bea
\Phi_{PP} &=& \frac{A_{\rm DM} \langle \sigma v\rangle_0}{8\pi M_{\rm DM}^2} \int_{E_{\rm min}}^{E_{\rm max}} dE_{\gamma} \frac{dN_{\gamma}}{dE_{\gamma}} .
\eea
Here $M_{\rm DM}$ is the mass of the dark matter particle, and $dN_\gamma /dE_\gamma$ is the prompt photon spectrum
produced per dark matter annihilation.
We set $\langle\sigma v\rangle_0=3 \times 10^{-26} \mathrm{~cm}^3 \mathrm{~s}^{-1}$ (i.e., the canonical 
annihilation cross-section of a weakly interacting massive particle (WIMP)).  $E_{\rm min}$ and $E_{\rm max}$ are the lower and upper limits on the energy range of the analysis.
The subhalo luminosity $L_{\rm sh}$ is therefore the number of photons emitted per unit time between $E_{\rm min}$
and $E_{\rm max}$.
$A_{\rm DM}$ is the dimensionless parameter which controls the luminosity distribution of subhalos;
$A_{\rm DM} =1$ corresponds to a thermal WIMP, given our assumption of the
subhalo mass function.

For a subhalo of mass $M$ at Galactocentric distance $r$, the luminosity probability distribution is taken to be
a log-normal distribution about the expectation value, given by~\cite{Koushiappas:2010}
\bea
P_L \left( L_{\rm sh}| M, r \right) &=&
\frac{1}{L_{\rm sh}\sqrt{2\pi} \sigma} \exp \left[- 
\frac{(\ln L_{\rm sh}/\s^{-1} - \langle \ln L_{\rm sh}/\s^{-1} \rangle)^2}{2\sigma^2} 
\right],
\eea
where 
\begin{equation}\label{eq:sigma_DM_abundance}
\sigma = 0.74 + 0.011 \ln(r/50\,{\rm kpc}) -0.003 \ln (M / 10^5 M_\odot).
\end{equation}
When integrating over subhalo mass below, we neglect the weak mass dependence of $\sigma$ and evaluate it at
$M = 10^5\,M_\odot$, where the last term in Eq.~(\ref{eq:sigma_DM_abundance}) vanishes.  For
$1\,M_\odot \le M \le 10^{10}\,M_\odot$, this term is less than 0.035 in magnitude.

Integrating over the mass of the subhalo, we can find the subhalo luminosity distribution 
in terms of the normalized quantities 
\bea
\Phi_{PP}^0 &=& \Phi_{PP} (A_{\rm DM} =1) ,
\nonumber\\
\tilde L_{\rm sh} &=& L_{\rm sh} / A_{\rm DM} .
\eea
Defining
\bea
\Delta &=&   \ln \tilde L_{\rm sh} /\s^{-1} - 77.4 + 0.23 \ln (r / 50\,\kpc) 
- \ln \left(\frac{8\pi \Phi_{PP}^0 }{10^{-28} \cm^3 \s^{-1} 
\gev^{-2}} \right) , 
\nonumber\\
\mu &=& \sigma^2(1-\beta)/0.87 + \Delta,
\eea
we have the luminosity distribution
\bea \label{eq:DM_luminosity_distribution}
\frac{d^2 N}{d\tilde L_{\rm sh} dV} &=& \frac{10^{5(1-\beta)}A  M_\odot  }{0.87 \tilde L_{\rm sh} \tilde r(1 + \tilde r)^2} \exp \left[ \frac{\mu^2 - \Delta^2}{2\sigma^2} \right] 
\frac{1}{\sqrt{2\pi}\sigma}\int_{\tilde M_\mathrm{min}}^{\infty} \exp \left[
-\frac{(\tilde M - \mu)^2}{2\sigma^2}
\right] d\tilde M
\nonumber\\
&=&  \frac{10^{5(1-\beta)}A  M_\odot  }{0.87 \tilde L_{\rm sh} \tilde r(1 + \tilde r)^2} \exp \left[ \frac{\mu^2 - \Delta^2}{2\sigma^2} \right] \left[\frac{1}{2}\,{\rm erfc}\left[(\tilde M_{\rm min}-\mu)/(\sqrt{2}\,\sigma)\right] \right] ,
\eea
where $\tilde M = 0.87 \ln (M / 10^5 M_\odot)$, and $\tilde M_{\rm min}$ is its value at $M_{\rm min}$.
Written in terms of $\tilde L_{\rm sh}$, this distribution does not depend on $A_{\rm DM}$, so
changing $A_{\rm DM}$ simply rescales the luminosities of the subhalos.

\subsection{Dark matter annihilation spectra}
\label{sec:Dark_Matter_Annihilation_Spectra}

\begin{figure}[t]
    \centering
    \includegraphics[width=0.49\textwidth]{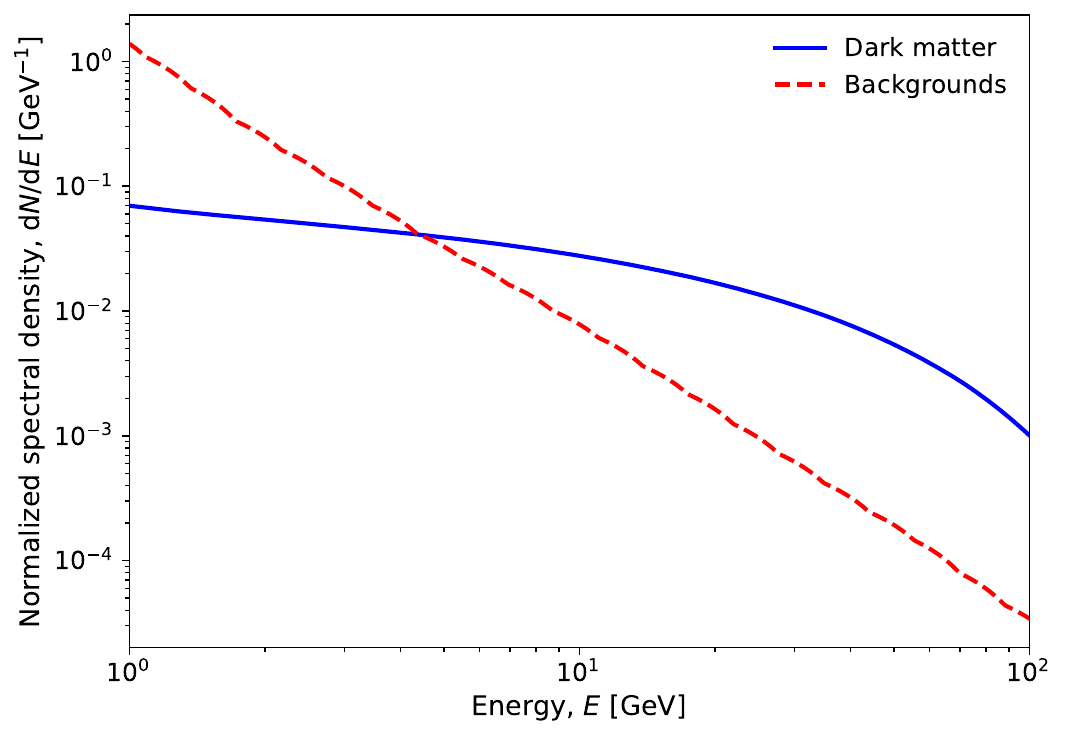}
    \hfill
    \includegraphics[width=0.49\textwidth]{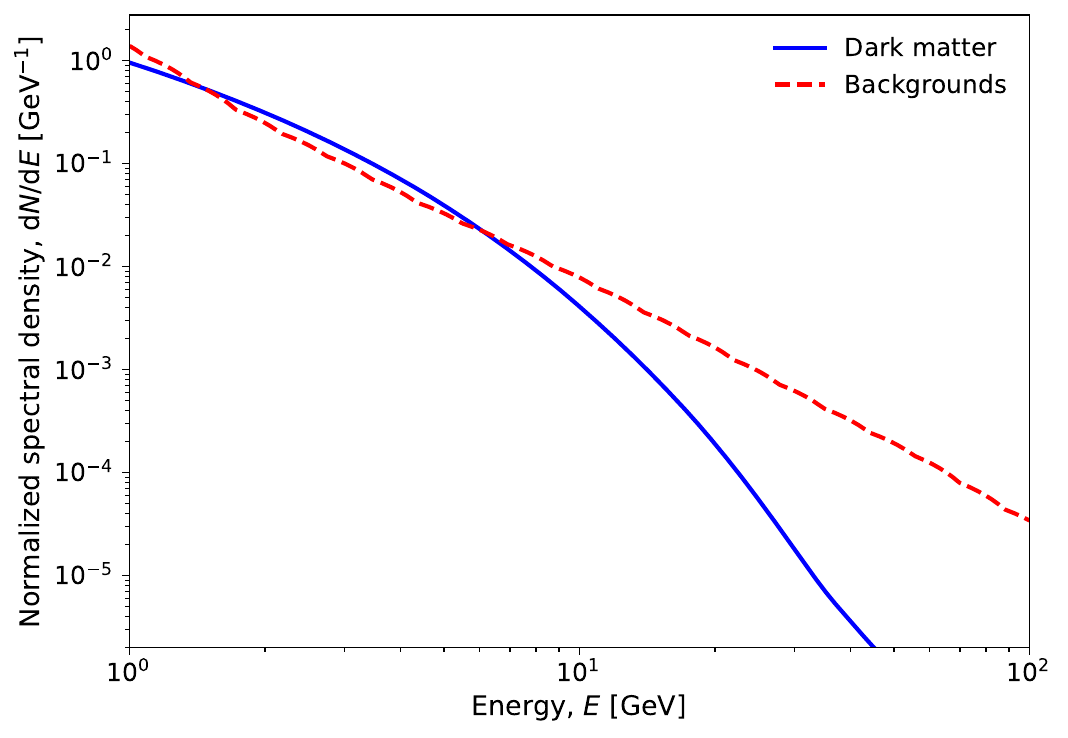}
    \caption{
        Normalized photon spectra for the $\bar \tau \tau$ channel with
        $M_{\rm DM}=200\,\mathrm{GeV}$ (left) and the \(\bar b b\) channel with
        $M_{\rm DM}=50\,\mathrm{GeV}$ (right). In each panel the dark matter spectrum
        (solid blue) is evaluated from tabulated annihilation yields.
        The background spectrum (dashed red) follows the interpolated
        Fermi-LAT isotropic background template.
        All curves are evaluated directly from the forward-model
        spectral functions and normalized separately such that
        $\int_{1\,\mathrm{GeV}}^{100\,\mathrm{GeV}}
        (dN/dE)\,dE=1$.
    }
    \label{fig:spectra}
\end{figure}

We consider the same two models of dark matter annihilation which were considered in 
\BCK.  In one scenario, dark matter annihilates to the 
$\bar \tau \tau$ final state, while in the other, dark matter annihilates to the 
$\bar b b$ final state.  These choices are made because the photon spectrum produced
by the $\bar \tau \tau$ final state (with $M_{\rm DM} = 200~\gev$) is noticeably different from that of
the Poisson-distributed background (Sec.~\ref{sec:diffuse}), while the photon spectrum arising from dark matter
annihilation to the $\bar b b$ final state (with $M_{\rm DM} \sim 50~\gev$) is similar to
that of the Poisson-distributed background at the low energies ($E \lesssim 10~\gev$) where most of
the photons are produced (see Fig.~\ref{fig:spectra}).\footnote{These channels are also motivated by physical considerations.  If
the dark matter particle is self-conjugate and if the theory respects minimal flavor violation, then annihilation
from an $s$-wave initial state to a fermion-antifermion pair (with fermion mass $m_f$)
is chirality-suppressed by the factor
$(m_f/M_{\rm DM})^2$ (see, for example, Ref.~\cite{Kumar:2013iva}).  The branching fraction is then dominated by the heaviest final states.  If the couplings 
are leptophilic, then dark matter will mainly annihilate to $\bar\tau \tau$, whereas if the dark matter couples 
mostly to quarks, then for the mass range we consider, the dominant final state will be $\bar b b$.}

For any choice of $M_{\rm DM}$ and final state, the prompt photon spectrum, which arises from final-state radiation and
from the hadronization and decay of the annihilation products, is obtained from the PPPC 4 DM ID tables in \texttt{AtProduction\_gammas.dat} that contain the complete gamma-ray fluxes at production and include electroweak corrections~\cite{Cirelli:2010xx,Ciafaloni:2010ti}.

\subsection{Diffuse flux model}
\label{sec:diffuse}

\subsubsection{Isotropic diffuse model}

We use the Fermi-LAT isotropic template
\texttt{iso\_P8R3\_SOURCE\_V3\_v1.txt}, which tabulates the differential
photon intensity \(I_{\rm iso}(E)\) in
\(\mathrm{photons\,cm^{-2}\,s^{-1}\,MeV^{-1}\,sr^{-1}}\).
We linearly interpolate the tabulated intensity and integrate it over the energy range
\(E \in [1 , 100]\,\mathrm{GeV}\).  We also integrate the intensity over the whole sky. Since \(I_{\rm iso}\) is constant over the sky, multiplying by \(4\pi\,\mathrm{sr}\) is sufficient. For a constant exposure
\(\mathcal{X}=4\,000\,\mathrm{cm^2\,yr}\), the expected full-sky count is
\bea
N_{\rm iso}
= 4\pi\,\mathcal{X}
  \int_{1\,\mathrm{GeV}}^{100\,\mathrm{GeV}}
  I_{\rm iso}(E)\,dE
\approx 793\,207.
\eea
At the chosen HEALPix resolution \(N_{\rm side}=64\), the sky contains
\(N_{\rm pix, full\ sky}=12N_{\rm side}^2=49\,152\) equal-area pixels, each with solid angle
\(\Omega_{\rm pix}=4\pi/N_{\rm pix, full\ sky}\approx 2.56\times10^{-4}\,\mathrm{sr}\).
This corresponds to an angular size of \(\sqrt{\Omega_{\rm pix}}\approx 0.9^\circ\). Thus, the expected isotropic
count per pixel is
\bea
\overline{C}_{\rm iso}
= \frac{N_{\rm iso}}{N_{\rm pix, full\ sky}}
\approx 16.1378~\mathrm{photons\,pixel^{-1}}.
\eea

\subsubsection{Anisotropic diffuse model}

We use the Fermi-LAT Galactic diffuse emission template
\texttt{gll\_iem\_v07.fits}, mapped to a HEALPix grid with
\(N_{\rm side}=64\),  which tabulates the differential
photon intensity \(I_{\rm aniso}(E,i)\) in
\(\mathrm{photons\,cm^{-2}\,s^{-1}\,MeV^{-1}\,sr^{-1}}\), where \(i\) labels the pixel. We mask the sky within a latitude of \(30^\circ\) of the Galactic disk and within a central angle of \(60^\circ\) of the Galactic Center, as these regions have very large flux with strong spatial variations relative to the dark matter signal we are trying to infer. The unmasked region of interest contains 
\(N_{\rm pix}=20\,246\) pixels.
We first sum the \(I_{\rm aniso}\) contributions over the unmasked sky (region of interest or ROI)  and then linearly interpolate this pixel-summed intensity along the energy axis. We then integrate the resulting intensity over the  energy range
\(E \in [1 , 100]\,\mathrm{GeV}\). The expected ROI-sky count is
\bea \label{eq:anisotropic_counts_total}
N_{\rm aniso}^{\rm ROI}
= \mathcal{X}\,\Omega_{\rm pix}
  \int_{1\,\mathrm{GeV}}^{100\,\mathrm{GeV}}
  \left[\sum_{i\in\mathrm{ROI}} I_{\rm aniso}(E,i)\right]\,dE
\approx 568\,015.
\eea
The mean expected count per ROI pixel is
\bea
\overline{C}_{\rm aniso}
= \frac{N_{\rm aniso}^{\rm ROI}}{N_{\rm pix}}
\approx 28.0557~\mathrm{photons\,pixel^{-1}}.
\eea

\subsubsection{Diffuse background model}

For our analyses, we use an isotropic diffuse flux model that has an expected count per pixel defined by 
\bea
\overline{C} = \overline{C}_{\rm iso} + \overline{C}_{\rm aniso} \approx 44.1935~\mathrm{photons\,pixel^{-1}}.
\eea
As in \BCK, $\overline{C}_{\rm aniso}$ only adds to the normalization of this isotropic background, and the
spectrum of the total background is set equal to that of the isotropic template.  Over the unmasked region, the
isotropic and Galactic diffuse templates have very similar spectra (\BCK), so this simplification should have little
effect.
When generating training data, we allow the normalization of the diffuse background to vary, while keeping the spectrum (as described above) fixed.  
We implement this by rescaling $\overline{C}$ by the parameter $A_\mathrm{BG}$. The value $A_\mathrm{BG}=1$ corresponds
to the diffuse background model defined above, and will be used for each test model which we analyze.

\subsection{Simulation-based inference with neural posterior estimation}
\label{sec:SBI_with_NPE}

\subsubsection{Data generation}
\label{sec:Data_Generation}

The scalar model parameters in Secs.~\ref{sec:Dark_Matter_Subhalo_Distribution}, \ref{sec:Dark_Matter_Annihilation_Spectra} and \ref{sec:diffuse} that need to be inferred in the DGRB are constructed into a parameter vector \(\boldsymbol{\theta}\) of dimension \(m\), corresponding to \(m\) inferred model parameters. A uniform prior is constructed in a linearly scaled \(m\)-dimensional parameter space. The prior is then sampled $h$ times, where $h$ is very large (\(h\sim{\cal O}(10^4)\)), to get \(\boldsymbol{\theta}\) samples. For each \(\boldsymbol{\theta}\) sample, \texttt{AEGIS} is then used to generate the raw photon data using the forward models in Secs.~\ref{sec:Dark_Matter_Subhalo_Distribution}, \ref{sec:Dark_Matter_Annihilation_Spectra} and \ref{sec:diffuse} using the constant exposure \(\mathcal{X} = 4\,000\,\mathrm{cm^2\,yr}\), where the parameter vector \(\boldsymbol{\theta}\) is used to evaluate the forward models. In this simplified model, instrument effects like the point spread function and energy dispersion are not applied. 
This simplification will be justified in our analysis because the pixel size and energy bin size will be chosen to be large enough that the effect of 
the energy and angular resolutions on the binning of the data will be small.  
The energy range of the photons generated by the Galactic point sources equals the energy range of the analysis, which is \([1,100]\rm \ GeV\).
The dark matter subhalo point sources are generated out to \(220\,\kpc\) from the observer along the line of sight, which is roughly the virial radius of the Milky Way.
The dark matter subhalos are generated in the luminosity range \([10^{13}, 10^{53}]\rm\,photons\,s^{-1}\). Only subhalos with flux at the instrument of \(<10^{-9}\rm\,photons\,cm^{-2}\,s^{-1}\) are generated, since very bright subhalos can be singly resolved and do not contribute to the diffuse background.

The resulting raw photon data from dark matter subhalos and diffuse background consist of 2D angles for the direction of incoming photons at the instrument, as well as the energies of the photons. Corresponding to each sampled \(\boldsymbol{\theta}\), a different raw photon data set is obtained. The ranges of the components of \(\boldsymbol{\theta}\) in the parameter space are chosen such that a \(\boldsymbol{\theta}\) value occurring at one of the corners of the hyperrectangular \(m\)-dimensional parameter space is extremely unlikely to generate data as seen by the instrument. These \(h\) data sets are called the training data sets because they will be used to train the neural network in Sec.~\ref{sec:Neural_Posterior_Estimation}.

Next, using \texttt{AEGIS}, the sky is pixelized using the HEALPix pixelization strategy with \(N_{\rm side} = 64\). Then, the sky within a latitude of \(30^\circ\) of the Galactic disk and within a central angle of \(60^\circ\) of the Galactic Center is masked, and photons coming from these masked directions are not used for downstream analyses. Each pixel is associated with a number of photons \(C\) that are present in that pixel. 
Each data set consists of \(N_{\rm pix} = 20\,246\) pixels after masking the Galactic disk and bulge. One cannot use NPE with such high dimensionality of \(N_{\rm pix}\). Hence, similar to \BCK, the data are compressed into a much lower-dimensional data set via histogramming, producing a summary statistic: either a counts-only histogram or a counts--energy histogram.

The counts-only histogram is a one-dimensional histogram generated by binning all the count values \(C\) in a given data set into \(N_C\) linearly spaced count bins, where the left edge of the first bin represents \(C=0\), and the last bin is an overflow bin, such that all counts that are greater than the left edge of the last bin will fall in that last bin. The left edge \(C_{\rm max}\) of the overflow bin is chosen to roughly coincide with the maximum count value present across all \(h\) data sets. The sum of histogram values in each counts-only histogram is \(N_{\rm pix}\).

Similarly, the counts--energy histogram is a two-dimensional histogram formed by binning the counts values along one axis and the energy values along the second axis. The counts axis is divided into \(N_C\) linearly spaced count bins. The energy axis is divided into \(N_E\) logarithmically spaced energy bins because the energy values vary over orders of magnitude from 1~GeV to 100~GeV, and also because the assumed spectrum of the background sources is very close to a power law, which on a log-log graph looks approximately like a straight line, thus giving a log-scaled energy axis good resolving power under fixed dimensionality constraints. Counts--energy cells sharing the same lower energy edge and the upper energy edge can be thought of as constructing a counts-only histogram, where the energy range of the photons considered lies between those two energy values. So the counts--energy histogram is effectively made up of \(N_E\) counts-only histograms. The \(C_{\rm max}\) value for each of the $N_E$ counts-only histograms takes on different values, and is determined by the maximum \(C\) value occurring in each of the $N_E$ counts-only histograms across all \(h\) data sets. This constructs a vector $\boldsymbol{C_{\rm max}}$. This adapted resolution in each counts-only histogram increases the resolving power of the entire counts--energy histogram under a fixed dimensionality constraint. The histogram values of the entire counts--energy histogram add up to  \(N_{\rm pix} \times N_E\). Each counts-only histogram's last bin is an overflow bin along the counts axis.

\subsubsection{Neural posterior estimation}
\label{sec:Neural_Posterior_Estimation}

Each sampled parameter vector \(\boldsymbol{\theta}_i\) is paired with its corresponding summary statistic histogram \(d_i\) to create \(h\) \(\left(\boldsymbol{\theta}_i, d_i\right)\) pairs, where \(i = 1, \ldots,h\). Each element of a summary statistic \(d_i\) is called a feature. If a particular feature is identical across all \(h\) training data sets, then that particular feature is dropped across all data sets. This is done because such a constant feature does not have any discriminating power when deciding if a given \(\boldsymbol{\theta}_i\) is more (or less) likely than some other \(\boldsymbol{\theta}_{i'}\), and also gives rise to undefined z-scored values (see Appendix~\ref{app:network_hyperparameters}).

We use NPE, as implemented in the \texttt{sbi}
package~\cite{Tejero-Cantero:2020,Boelts:2025}, to approximate the posterior
distribution $p(\boldsymbol{\theta}\mid d)$. We run the package's
sequential NPE method for a single round, with all training
simulations drawn from the prior. In this case it reduces to
standard NPE, and the trained network can be applied to any
data set without retraining. The posterior is represented by a
conditional neural spline flow, which constructs
a flexible probability distribution by applying a
sequence of invertible transformations to a standard
multivariate Gaussian distribution. Each spline coupling
layer uses a feed-forward residual neural network~\cite{Durkan:2019},
known as a conditioner, which takes one summary
statistic $d_i$ and a subset of the corresponding parameter-space
coordinates \(\boldsymbol{\theta}_i\) as inputs and determines the parameters of invertible
monotonic rational-quadratic splines~\cite{Durkan:2019} applied to the
remaining coordinates. The spline coupling layers are
interleaved with invertible linear mixing layers~\cite{Durkan:2019}.
Composing these transformations allows the network to
represent complex posterior distributions, including
correlations, skewness, and non-Gaussian features, while
retaining a tractable probability density.

The network is trained on simulated pairs
$(\boldsymbol{\theta}_i,d_i)$ by minimizing the
loss function
\begin{equation}
    \mathcal{J}(\boldsymbol{\phi})
    \equiv -\frac{1}{N_{\mathrm{train}}}
    \sum_{i=1}^{N_{\mathrm{train}}}
    \ln q_{\boldsymbol{\phi}}
    (\boldsymbol{\theta}_i\mid d_i),
\end{equation}
where $\boldsymbol{\phi}$ denotes the state of the  internal trainable network
parameters like weights and biases, and $ q_{\boldsymbol{\phi}}
    (\cdot\mid \cdot)$ is the neural
approximation to the posterior $p(\boldsymbol{\theta}\mid d)$. \(N_{\mathrm{train}}\) is the number of \((\boldsymbol{\theta}_i,d_i)\) pairs used to train the neural network. Training proceeds in mini-batches,
with gradients propagated backwards through the
network and its weights updated using the Adam
optimizer~\cite{Goodfellow:2016}. A held-out validation set of $(\boldsymbol{\theta}_i,d_i)$ pairs monitors
generalization by evaluating the loss function on the validation set. Training stops when the validation
loss stops improving within error bounds. The internal network parameters
 achieving the lowest validation loss during the training
are retained. Once trained, the network can generate
posterior samples or \(\boldsymbol{\theta}\) samples, conditioned on an observed summary
statistic $d_{\mathrm{obs}}$. Appendix~\ref{app:network_hyperparameters} shows the network training hyperparameters that were tuned by the user to achieve the results in Secs.~\ref{sec:tau_2param}, \ref{sec:tau_3param} and \ref{sec:b_2param}.

\section{Results}
\label{sec:Results}

For the purpose of this mock analysis, we choose a setup that is similar to that considered in 
\BCK.  In particular, we will assume that all sources of the DGRB are 
distributed isotropically.  For dark matter subhalos, we will assume that the distribution of 
subhalos along every line of sight is the same as would be found along a line of sight $40^\circ$ 
from the GC.  As a result, the energy-dependent photon count distribution in each pixel will be 
the same.  This choice amounts to throwing out some information from the correlation between 
pixels, but will tend to be a good approximation far from the GC and the Galactic plane.  As a
result, following \BCK, we mask the region within $30^\circ$ of the
Galactic plane and within $60^\circ$ of the GC, leaving a region for which isotropy will
likely be a good approximation.
Since we have taken the sources to be isotropically distributed,
the only effect of the mask size will be to determine the number of pixels from which photon data 
will be available.

We first consider the scenario in which dark matter annihilates to $\bar \tau \tau$.  As shown in 
the left panel of Fig.~\ref{fig:spectra}, the spectra of this annihilation channel and of the 
Poisson-distributed background are noticeably different, and we expect that the use of energy information 
will allow us to obtain tighter constraints on the source composition of the mock data.

\begin{figure}
    \centering
    \includegraphics[scale=0.5]{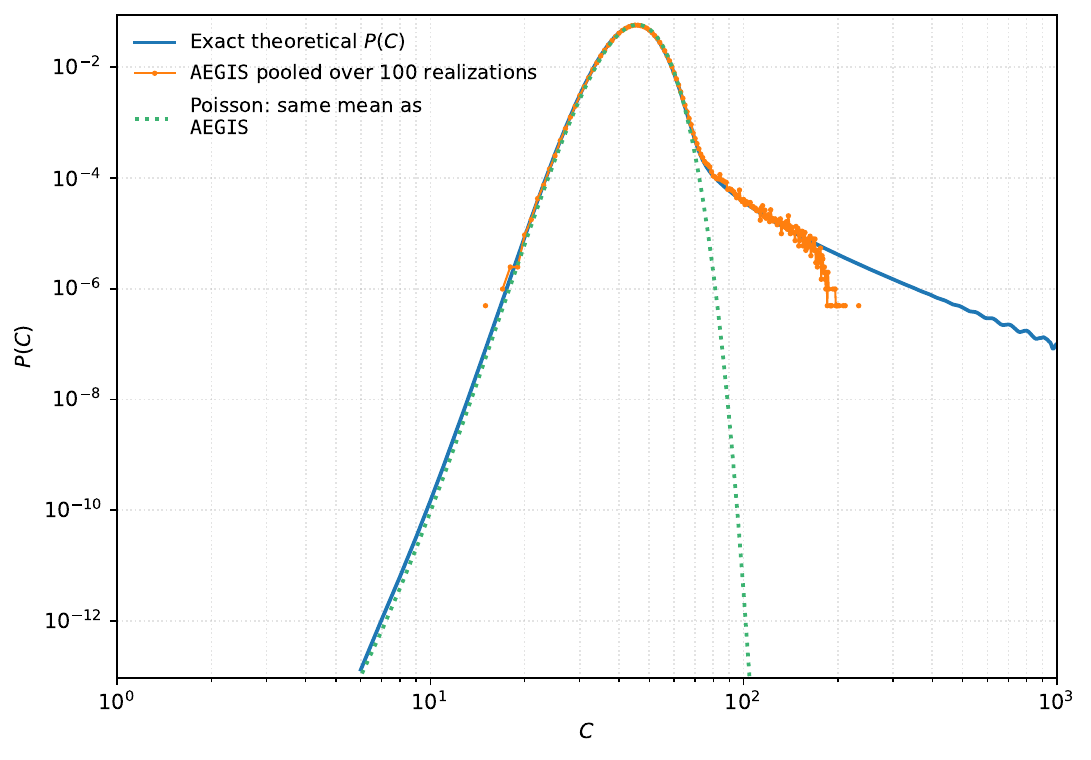}
    \caption{Comparison of the empirical \texttt{AEGIS} and exact theoretical photon count probability distributions, $P(C)$, for the $\bar \tau \tau$ channel at the test point $\boldsymbol{\theta}_{\rm test}=(A_{\rm DM}^{\rm test},A_{\rm BG}^{\rm test})=(200,1)$ with $M_{\rm DM}$ fixed to 200~GeV. The empirical $P(C)$ (orange) was obtained by pooling 100 \texttt{AEGIS} test realizations, which together contained 2\,024\,600 unmasked pixels, and binning their photon counts in unit-width count bins. The exact $P(C)$ (blue) was computed at the same $\boldsymbol{\theta}_{\rm test}$ using the fast Fourier transform method of Ref.~\cite{Lee:2009} and \BCK, without the flux cut applied to the \texttt{AEGIS} subhalos. The green dotted line is a Poisson distribution with the same mean as the \texttt{AEGIS} data. The isolated orange \texttt{AEGIS} points at the lowest and highest $C$ each correspond to a single pixel ($P \approx 5\times10^{-7}$) and so are dominated by shot noise.}
    \label{fig: test P(C) tau-2 params}
\end{figure}

In Fig.~\ref{fig: test P(C) tau-2 params}, we plot the photon count distribution $P(C)$ in a single pixel for photons in the
energy range $1$--$100~\gev$ ($P(C)$ is the same for all pixels).  Since we consider here only a single 
energy bin, it is computationally tractable to determine the exact non-Poisson photon count distribution 
using the method described in Ref.~\cite{Lee:2009} and \BCK.  
This exact photon count distribution is plotted as the blue line (the small wiggles at large $C$ result from the limited
numerical precision of the Fourier transform used in Ref.~\cite{Lee:2009} and \BCK).
We can compare this photon count distribution to that produced by \texttt{AEGIS} from the normalized histograms of photon counts in
2\,024\,600 pixels, drawn from 100 sky maps (orange line).  For comparison, the green dotted line shows a Poisson
distribution with the same mean as the \texttt{AEGIS} data.

The non-Poisson tail at large $C$ is evident in Fig.~\ref{fig: test P(C) tau-2 params}, driven by fluctuations in the 
number of subhalos along the line of sight.  We see that the photon count distribution in simulated data produced by 
\texttt{AEGIS} reproduces the exact calculation of $P(C)$, including the non-Poisson tail, for $C \lesssim 150$.
However, the estimate of $P(C)$ produced from simulated \texttt{AEGIS} data underestimates the exact result for 
$C \gtrsim 150$.  This deviation is likely not due to the limited amount of simulated data, since the simulated
data deviate from the exact result for values of $C$ for which $P(C) \sim 10^{-5}$, and which should be reasonably well
sampled in $2 \times 10^6$ randomly generated pixels.  Instead, the deviation results from the flux cut described in
Sec.~\ref{sec:Data_Generation}. \texttt{AEGIS} only generates subhalos with flux below
$10^{-9}\,\mathrm{photons\,cm^{-2}\,s^{-1}}$, so for the exposure $\mathcal{X} = 4\,000\,\mathrm{cm^2\,yr}$ no single
subhalo contributes more than about 126 expected photons. Together with the counts from the other sources in the
pixel, this limits how far into the tail the \texttt{AEGIS} $P(C)$ can extend. The exact calculation does not include
this cut, and so it includes bright subhalos that \texttt{AEGIS} does not generate.

The flux cut reflects a step in a real analysis rather than a limitation of \texttt{AEGIS}. In an analysis of Fermi-LAT
data, sources bright enough to be individually resolved are removed before the diffuse emission is studied. For such
diffuse data, the appropriate theoretical $P(C)$ is the one computed with the same flux cut, and the exact curve in
Fig.~\ref{fig: test P(C) tau-2 params}, which has no cut, is not fully valid at large $C$. We therefore expect
\texttt{AEGIS} to reproduce the theoretical $P(C)$ at all $C$ once the same flux cut is included in the exact
calculation. The agreement for $C \lesssim 150$ also shows that the threshold $\epsilon = 10^{-3}$ is small enough to
reproduce the non-Poisson tail. Since the training and test simulations both include the flux cut, it does not affect
the inference results presented below.

\subsection{\texorpdfstring{Inferring $A_{\rm DM}$ and $A_{\rm BG}$ for the $\bar \tau \tau$ channel}{Inferring A\_DM and A\_BG for the tau-bar tau channel}}
\label{sec:tau_2param}

\begin{figure}
    \centering
    \includegraphics[scale = 0.5]{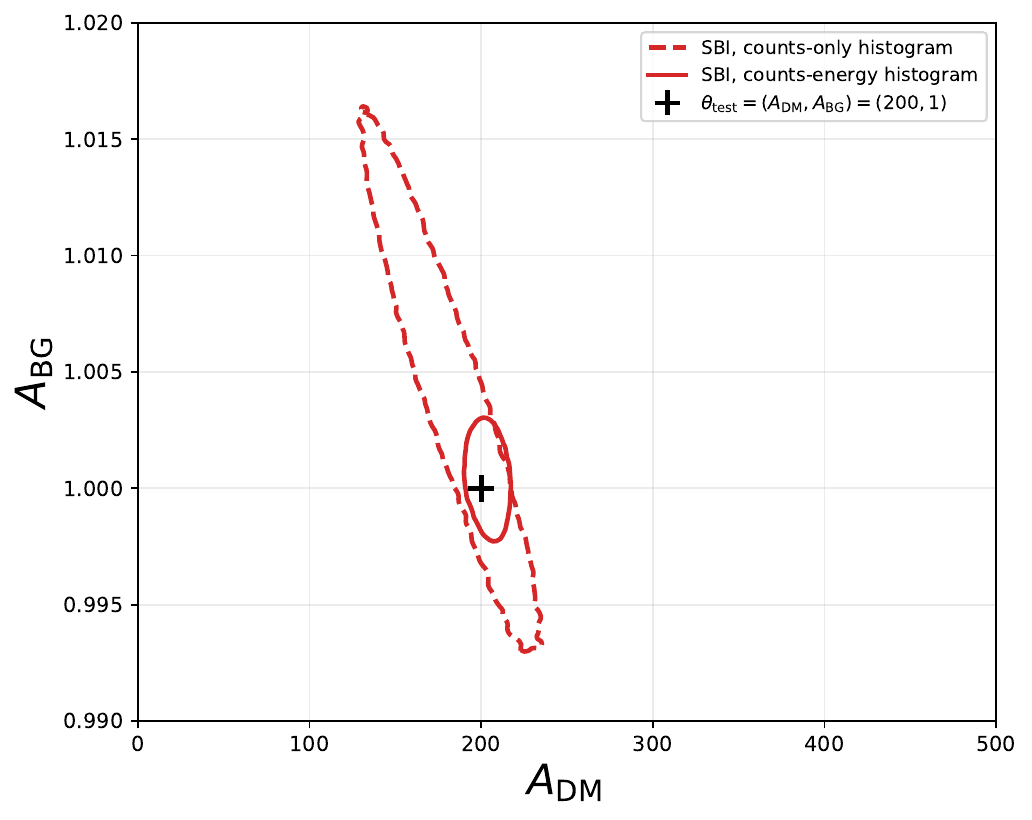}
    \caption{The 95\% credible contours of the SBI posterior for the two-parameter \(\bar \tau \tau\) channel model, using the
    counts-only histogram (dashed) and the counts--energy histogram (solid) as the summary statistic. Both
    posteriors are conditioned on the same \texttt{AEGIS} test realization, chosen at random from the 100
    realizations used in Table~\ref{tab:posterior_moments_tau_2param}. These were generated at
    \(\boldsymbol{\theta}_{\mathrm{test}}=(A_{\mathrm{DM}}^{\mathrm{test}},A_{\mathrm{BG}}^{\mathrm{test}})=(200,1)\)
    (cross), with \(M_{\mathrm{DM}}=200\,\mathrm{GeV}\) fixed.}
    \label{fig:Comparison_two_sbi_posterior_contours_tau_channel_2param}
\end{figure}

We consider the case in which dark matter annihilates to the $\bar \tau \tau$ final state, and first consider the
scenario in which the dark matter mass is kept fixed at $M_{\rm DM} = 200~\gev$.  In this case, the only parameters 
of our source models are the normalizations, $A_{\rm DM}$ and $A_{\rm BG}$.  

\subsubsection{SBI posterior using counts-only histogram as summary statistic}

We first choose as a summary statistic the normalized histogram of photon counts in pixels, for photons in the 
$1$--$100~\gev$ range, using \(N_C=15\) count bins with \(C_{\rm max} = 297\).  
This summary statistic does not use any energy information beyond the overall 
energy range.  We train the neural network with the summary statistics produced from  
\(h = 14\,000\) simulations
generated by \texttt{AEGIS}, each with a value of $A_{\rm DM}$ and $A_{\rm BG}$ drawn 
randomly from the prior ranges \(A_{\rm DM} \in [0, 500]\) and \(A_{\rm BG} \in [0.99, 1.02]\). None of the \(N_C=15\) features of the histogram were found to be constant across all simulations, and hence all features were retained. We then have the network estimate the posterior after providing 
test data produced by \texttt{AEGIS} for a 
model with $A_{\rm DM}=200$, $A_{\rm BG} = 1$.  The 95\% credible region of the estimated posterior for one such
test data set, chosen at random from the 100 described below, is shown as the dashed contour in Fig.~\ref{fig:Comparison_two_sbi_posterior_contours_tau_channel_2param}. 

To test the bias of the network results, we produce $R = 100$ test data sets with \texttt{AEGIS}
at the same model point above, and use the neural network to estimate the posterior distribution for each
test data set.  For test data set $i$ and parameter $j$, we then find the mean $\mu_{i,j}$ and the variance
$\sigma_{i,j}^2$ of the posterior distribution, where for each parameter we marginalize over the other parameter.
For the counts-only histograms (here and in Sec.~\ref{sec:b_2param}), the prior range was not always wide enough to
contain the whole posterior, so we instead take $\mu_{i,j}$ to be the mode of the marginal posterior and
$\sigma_{i,j} = {\rm FWHM}_{i,j}/\sqrt{8\ln 2}$, where ${\rm FWHM}_{i,j}$ is its full width at half maximum.  For a
Gaussian posterior, these equal the mean and standard deviation.
We summarize these quantities with the average, over the $R$ test data sets, of the posterior means and the root-mean-square (RMS) average of the
posterior widths,
\begin{equation}
\bar{\mu}_j = \frac{1}{R}\sum_{i=1}^{R}\mu_{i,j} , \qquad
\sigma_{{\rm RMS},j} = \left[ \frac{1}{R}\sum_{i=1}^{R}\sigma_{i,j}^2 \right]^{1/2} .
\label{eq:mubar_sigmarms}
\end{equation}
Their standard errors, denoted SE, are
\begin{eqnarray}
{\rm SE}(\bar{\mu}_j) &=& \left[ \frac{1}{R(R-1)} \sum_{i=1}^{R}(\mu_{i,j}-\bar{\mu}_j)^2 \right]^{1/2} ,
\nonumber\\
{\rm SE}(\sigma_{{\rm RMS},j}) &\approx& \frac{1}{2\sigma_{{\rm RMS},j}}
\left[ \frac{1}{R(R-1)} \sum_{i=1}^{R}(\sigma_{i,j}^2-\sigma_{{\rm RMS},j}^2)^2 \right]^{1/2} .
\label{eq:standard_errors}
\end{eqnarray}
The first is the standard error of the mean.  The second follows from propagating the standard error of the mean
of $\sigma_{i,j}^2$ through the square root in Eq.~(\ref{eq:mubar_sigmarms}).  Both are derived in
Appendix~\ref{app:standard_errors}.
In the upper rows of Table~\ref{tab:posterior_moments_tau_2param} we present the offset of $\bar{\mu}$ from the
true parameter value, $\bar{\mu}-\theta_{\rm test}$, and $\sigma_{\rm RMS}$,
together with their standard errors, for each parameter.
$\sigma_{\rm RMS}$ characterizes the half-width of the $68\%$ credible interval estimated from the posterior distribution 
of a single realization of the test data.  If the posterior distribution produced by the network is 
unbiased, then $\sigma_{\rm RMS}/\sqrt{R} = \sigma_{\rm RMS}/10$ should characterize the deviation of $\bar{\mu}$ from the true parameter value.  We see from 
the upper rows of Table~\ref{tab:posterior_moments_tau_2param} that for both $A_{\rm DM}$ and $A_{\rm BG}$, 
$\bar{\mu}$ lies within one standard error, ${\rm SE}(\bar{\mu})$, of the true value, indicating that any bias in the
posterior estimate produced by the network is small.

\begin{table*}
 \centering
 \renewcommand{\arraystretch}{1.35}
 \begin{tabular}{|p{0.08\textwidth}|p{0.12\textwidth}|p{0.13\textwidth}|p{0.16\textwidth}|p{0.15\textwidth}|p{0.18\textwidth}|}
 \hline
 $j$ & $\theta_{\mathrm{test},j}$ & $\bar{\mu}_j-\theta_{\mathrm{test},j}$ & $\mathrm{SE}(\bar{\mu}_j)$ & $\sigma_{\text{RMS},j}$ & $\mathrm{SE}(\sigma_{\mathrm{RMS},j})$ \\
 \hline
 \multicolumn{6}{|l|}{\textit{Counts-only histogram}} \\
 \hline
 $A_{\rm DM}$ & 200 & $-0.9$ & 2.1 & 20.40 & 0.20 \\
 \hline
 $A_{\rm BG}$ & 1 & $+2.4 \times 10^{-4}$ & $5.3 \times 10^{-4}$ & $4.412 \times 10^{-3}$ & $5.4 \times 10^{-5}$ \\
 \hline
 \multicolumn{6}{|l|}{\textit{Counts--energy histogram}} \\
 \hline
 $A_{\rm DM}$ & 200 & $-0.42$ & 0.47 & 7.20 & 0.18 \\
 \hline
 $A_{\rm BG}$ & 1 & $-6 \times 10^{-5}$ & $1.2 \times 10^{-4}$ & $1.277 \times 10^{-3}$ & $1.4 \times 10^{-5}$ \\
 \hline
 \end{tabular}
 \caption{Posterior-moment summary for the two-parameter \(\bar \tau \tau\) channel SBI
 	posterior, using the counts-only histogram (upper rows) and the counts--energy histogram (lower rows) as the
 	summary statistic. In both cases the trained
 	posterior was conditioned separately on \(R=100\) \texttt{AEGIS} test-data
 	realizations generated at
 	\(\boldsymbol{\theta}_{\mathrm{test}}
 	=(A_{\mathrm{DM}}^{\mathrm{test}},A_{\mathrm{BG}}^{\mathrm{test}})
 	=(200,1)\), with \(M_{\mathrm{DM}}=200\,\mathrm{GeV}\) fixed. For each
 	conditioned two-parameter posterior, \(N=50\,000\) joint samples of \(\boldsymbol{\theta} \equiv (A_{\mathrm{DM}},A_{\mathrm{BG}})\) were drawn.
 	The quantities \(\bar{\mu}_j\) and \(\sigma_{\text{RMS},j}\) and their standard errors are defined in
 	Eqs.~(\ref{eq:mubar_sigmarms}) and (\ref{eq:standard_errors}).
 }
 \label{tab:posterior_moments_tau_2param}
\end{table*}

\subsubsection{SBI posterior using counts--energy histogram as summary statistic}

Thus far, we have not used energy information.  To determine how much our ability to 
reconstruct the parameters of the input model improves once energy information is included, 
we redo the previous analysis, but instead use as a summary statistic the normalized
counts--energy histogram.  We use \(N_E=10\) logarithmically spaced energy bins between 1 and
100~GeV, and \(N_C=15\) linearly spaced pixel count bins with an energy-dependent upper limit using \(\boldsymbol{C_{\rm max}} = [56,\,37,\,36,\,36,\,36,\,44,\,47,\,47,\,41,\,24]\).
None of the \(N_C \times N_E =150\) features of the histogram were found to be constant across all simulations, and hence all features were retained for training the network.
The network is trained on the same \(h =14\,000\) \texttt{AEGIS} simulations as in the counts-only analysis, with the photons
binned in both counts and energy.
We again find
the mean and variance of the marginalized posterior distributions for $A_{\rm DM}$ and $A_{\rm BG}$ for each of the
100 test data sets.  We show $\bar{\mu}$ and $\sigma_{\rm RMS}$ for each parameter in 
the lower rows of Table~\ref{tab:posterior_moments_tau_2param}.  As for the counts-only histogram, $\bar{\mu}$ lies
within one standard error of the true value for both parameters.  We can in particular compare typical 
uncertainties obtained from NPE using the counts--energy histogram to those obtained
using the counts-only histogram.  We see that using energy information reduces the 
parameter uncertainties ($\sigma_{\rm RMS}$) by a factor of $\sim 3$.
This result is consistent with Refs.~\cite{Christy:2020khq,List:2025qbx}, which found that the use of energy information in neural network SBI substantially improves one's 
ability to reconstruct the origin of the Galactic Center gamma-ray excess.
The solid contour in Fig.~\ref{fig:Comparison_two_sbi_posterior_contours_tau_channel_2param} shows the counts--energy
posterior for the same test data set as the dashed contour, also illustrating the reduction in parameter uncertainty obtained using 
the counts--energy histogram.

We can also test the coverage of posterior distributions by determining the fraction of the 100 
data realizations for which the true model lies within the $68\%$ and $95\%$ credible regions
of the estimated posterior.  Those results are presented in Table~\ref{tab:coverage_tau_2param_counts_energy}.  
We see that the coverage of the estimated posterior is consistent with the expected $68\%$ and $95\%$ levels.
A coverage analysis was not carried out for the ABC posteriors in \BCK{}, so this is a new check on the
reliability of the estimated posterior.

\begin{table*}
    \centering
    \renewcommand{\arraystretch}{1.35}
    \begin{tabular}{|p{0.18\textwidth}|
            p{0.15\textwidth}|
            p{0.16\textwidth}|
            p{0.18\textwidth}|
            p{0.15\textwidth}|}
        \hline
        $\boldsymbol{\theta}_{\mathrm{test}}$ inside $\boldsymbol{p}$-region
        & \begin{tabular}{c}\# out of\\$R=100$\\ realizations\\ $\boldsymbol{k}$\end{tabular}
        & \begin{tabular}{c}Theoretical\\ mean of $k$:\\$\boldsymbol{\langle k \rangle}=Rp$\end{tabular}
        & \begin{tabular}{c}Theoretical std\\deviation of $k$:\\$\boldsymbol{\sigma_k}=\sqrt{Rp(1-p)}$\end{tabular}
        & \begin{tabular}{c}Pull\\$(k-\langle k \rangle)/\sigma_k$ \end{tabular}\\
        \hline
        $p=68\%$ & 71 & 68 & 4.66 & $+0.64$ \\
        $p=95\%$ & 96 & 95 & 2.18 & $+0.46$ \\
        \hline
    \end{tabular}
    \caption{Empirical coverage analysis of the
two-parameter $\bar \tau \tau$ channel SBI posterior using the counts--energy histogram
summary statistic. The trained posterior was conditioned separately on $R=100$ \texttt{AEGIS} test-data realizations
generated at
$\boldsymbol{\theta}_{\mathrm{test}}
=(A_{\mathrm{DM}}^{\rm test},A_{\mathrm{BG}}^{\rm test})=(200,1)$,
with $M_{\mathrm{DM}}=200\,\mathrm{GeV}$ fixed.
For each $p$-level contour of the posterior, $k$ is the number of test realizations for which $\boldsymbol{\theta}_{\mathrm{test}}$ was inside the $p$-level contour.
When $k$ is modeled as a binomial random variable $k\sim\operatorname{Binomial}(R,p)$, then the theoretical mean is
$\langle k \rangle=Rp$ and theoretical standard deviation is $\sigma_k=\sqrt{Rp(1-p)}$.
The observed pulls are computed as the deviation of $k$ in terms of $\sigma_k$ away from $\langle k \rangle$, and are consistent with
the expected statistical fluctuations of a calibrated posterior.}
    \label{tab:coverage_tau_2param_counts_energy}
\end{table*}

\subsection{\texorpdfstring{Inferring $A_{\rm DM}$, $A_{\rm BG}$ and $M_{\rm DM}$ for the $\bar \tau \tau$ channel}{Inferring A\_DM, A\_BG and M\_DM for the tau-bar tau channel}}
\label{sec:tau_3param}

We now consider  an analysis with three parameters in which, in addition to the normalizations of the sources,  
the mass of the dark matter particle is allowed to vary.  
Varying the mass of the dark matter particle will change the photon spectrum produced by 
dark matter annihilation.  This is an example in which the spectrum of a source class is not 
determined a priori, but is recovered along with the normalization from the posterior distribution.

The neural network was trained using \(h = 14\,000\)
simulations in which the parameters were allowed to vary within the ranges 
$A_{\rm DM} \in [0,500]$, $A_{\rm BG} \in [0.990,1.020]$ and $M_{\rm DM} \in [175,300]~\gev$.  The summary 
statistic used was the counts--energy histogram, with \(N_E=10\) logarithmically 
spaced energy bins between 1 and 100~GeV.  We use \(N_C=15\) linearly spaced pixel count bins, with 
an energy-dependent upper limit using \(\boldsymbol{C_{\rm max}} = [51,\,37,\,36,\,33,\,42,\,44,\,46,\,42,\,43,\,30]\).  
None of the \(N_C \times N_E =150\) features of the histogram were found to be constant across all simulations, and hence all features were retained for training the network.

\begin{figure}
    \centering
    \includegraphics[scale = 0.5]{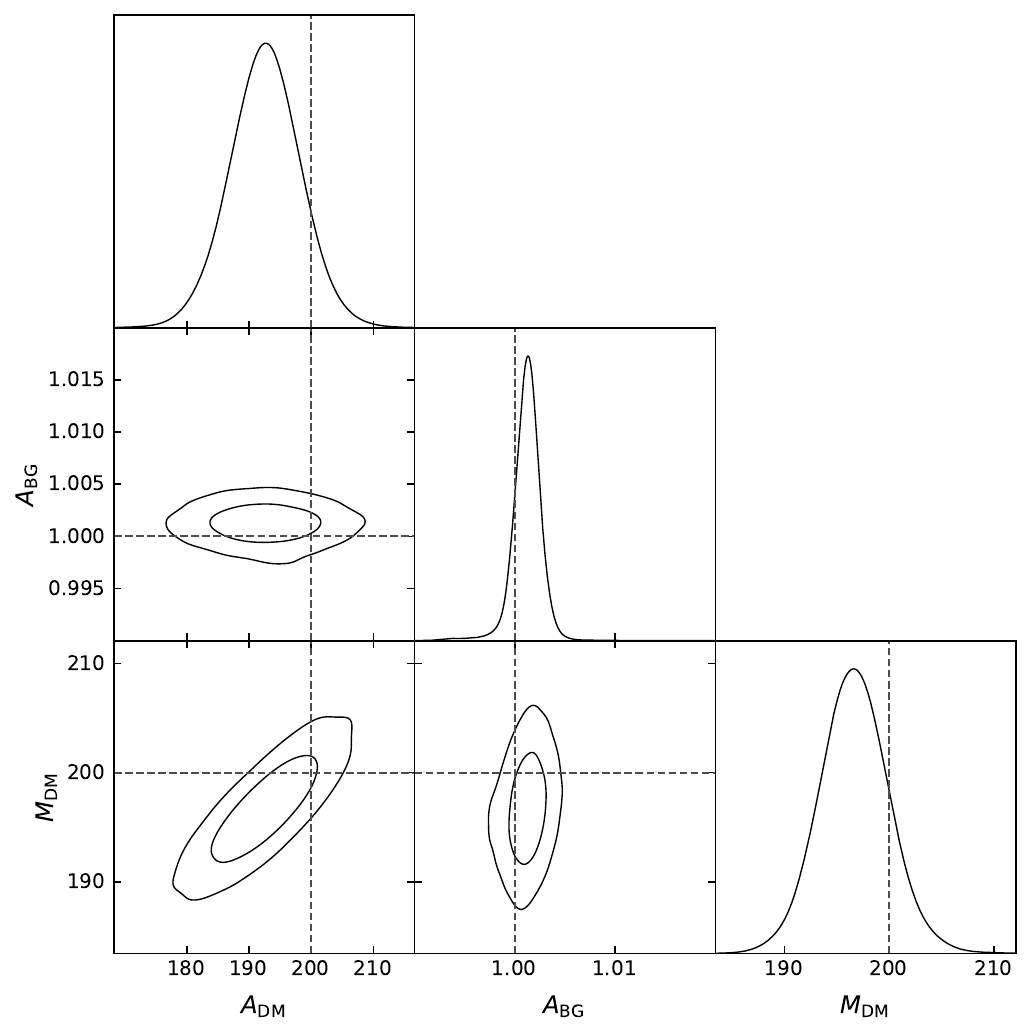}
    \caption{SBI posterior for the three-parameter $\bar \tau \tau$ channel model, $\boldsymbol{\theta}=(A_{\rm DM},A_{\rm BG},M_{\rm DM})$, with $M_{\rm DM}^{\rm test}$ expressed in GeV.  Uniform priors were used over $A_{\rm DM}\in[0,500]$, $A_{\rm BG}\in[0.990,1.020]$, and $M_{\rm DM}\in[175,300]~{\rm GeV}$. Each simulation was represented by a counts--energy histogram consisting of 10 logarithmically spaced energy bins between 1 and 100~GeV and 15 linearly spaced pixel-count bins from $C=0$ to an energy-bin-dependent maximum value of $C$. The posterior was conditioned on an \texttt{AEGIS} test data set generated at $\boldsymbol{\theta}_{\rm test}=(200,1,200~{\rm GeV})$. The diagonal panels show the one-dimensional marginalized posterior densities, while the lower-triangular panels show the pairwise 68\% and 95\% credible contours. The dashed gray lines mark $\boldsymbol{\theta}_{\rm test}$.}
    \label{fig:SBI posterior energy info tau 3 params}
\end{figure}

In Fig.~\ref{fig:SBI posterior energy info tau 3 params}, 
we present the posterior obtained from the trained network, analyzing a  
single test data realization generated by \texttt{AEGIS} assuming a true model with 
$A_{\rm DM} = 200$, $A_{\rm BG} = 1$ and $M_{\rm DM} = 200~\gev$.
We then analyze 100 separate test data sets produced by \texttt{AEGIS} from the same 
model given above, and for each data set obtain the mean and variance of the 
marginalized posterior distribution for each parameter.  
In Table~\ref{tab:posterior_moments_tau_3param_counts_energy}, we present $\bar{\mu}$ 
and $\sigma_{\rm RMS}$ for each of the three parameters.  The ABC constraints obtained by \BCK{} for the
$\bar \tau \tau$ channel with the same true model were around 6, 2 and 6 times broader for $A_{\rm DM}$, $A_{\rm BG}$ and
$M_{\rm DM}$, respectively, as estimated from the widths of the marginalized posteriors in their Fig.~5.  Again, 
we find that $\sigma_{\rm RMS}/10$ characterizes the expected difference between the 
true model parameter values and $\bar{\mu}$, 
and our results indicate no noticeable bias.  
It is notable that this analysis not only recovers the dark matter particle mass of the 
true model, but also recovers the two source normalizations with precision similar to 
what was obtained in the previous two-parameter analysis.

In Table~\ref{tab:coverage-tau-channel-3params-counts-energy}, 
we present the fraction of our 100 posterior distributions for which the true model lies within 
the 68\% and 95\% credible regions; these results confirm that the posterior estimate has the correct coverage.

\begin{table*}
\centering
\renewcommand{\arraystretch}{1.35}
\begin{tabular}{|p{0.18\textwidth}|
p{0.15\textwidth}|
p{0.16\textwidth}|
p{0.18\textwidth}|}
\hline
\(j\)
& \(\theta_{\mathrm{test},j}\)
& \(\bar{\mu}_j-\theta_{\mathrm{test},j}\)
& \(\sigma_{\text{RMS},j}\) \\
\hline
\(A_{\rm DM}\)
& \(200\)
& \(+0.37\)
& \(7.15\) \\
\hline
\(A_{\rm BG}\)
& \(1\)
& \(-3 \times 10^{-7}\)
& \(1.28 \times 10^{-3}\) \\
\hline
\(M_{\rm DM}\)
& \(200\,\mathrm{GeV}\)
& \(-0.15\,\mathrm{GeV}\)
& \(3.76\,\mathrm{GeV}\) \\
\hline
\end{tabular}
\caption{Posterior-moment summary for the three-parameter \(\bar \tau \tau\) channel SBI
posterior using the counts--energy histogram summary statistic. The trained
posterior was conditioned separately on \(R=100\) \texttt{AEGIS} test-data
realizations generated at
\(\boldsymbol{\theta}_{\mathrm{test}}
=(A_{\mathrm{DM}}^{\mathrm{test}},A_{\mathrm{BG}}^{\mathrm{test}},
M_{\mathrm{DM}}^{\mathrm{test}})
=(200,1,200\,\mathrm{GeV})\). For each
conditioned three-parameter posterior, \(N=50\,000\) joint samples of
\(\boldsymbol{\theta}\equiv
(A_{\mathrm{DM}},A_{\mathrm{BG}},M_{\mathrm{DM}})\) were drawn, and the
mean \(\mu_{i,j}\) and standard deviation \(\sigma_{i,j}\) of the marginalized
posteriors were computed for each test realization \(i\) and each parameter
\(j\). The table compares the test values with the mean of the marginalized
posterior moments:
\(\bar{\mu}_j=R^{-1}\sum_{i=1}^{R}\mu_{i,j}\) and
\( \sigma_{\text{RMS},j}=\left[ R^{-1}\sum_{i=1}^{R}\sigma^2_{i,j} \right]^{1/2} \).}
\label{tab:posterior_moments_tau_3param_counts_energy}
\end{table*}

\begin{table*}
    \centering
    \renewcommand{\arraystretch}{1.35}
    \begin{tabular}{|p{0.18\textwidth}|
            p{0.15\textwidth}|
            p{0.16\textwidth}|
            p{0.18\textwidth}|
            p{0.15\textwidth}|}
        \hline
        $\boldsymbol{\theta}_{\mathrm{test}}$ inside $\boldsymbol{p}$-region
        & \begin{tabular}{c}\# out of\\$R=100$\\ realizations\\ $\boldsymbol{k}$\end{tabular}
        & \begin{tabular}{c}Theoretical\\ mean of $k$:\\$\boldsymbol{\langle k \rangle}=Rp$\end{tabular}
        & \begin{tabular}{c}Theoretical std\\deviation of $k$:\\$\boldsymbol{\sigma_k}=\sqrt{Rp(1-p)}$\end{tabular}
        & \begin{tabular}{c}Pull\\$(k-\langle k \rangle)/\sigma_k$ \end{tabular}\\
        \hline
        $p=68\%$ & 73 & 68 & 4.66 & $+1.07$ \\
        $p=95\%$ & 98 & 95 & 2.18 & $+1.38$ \\
        \hline
    \end{tabular}
    \caption{Empirical coverage analysis of the
three-parameter $\bar \tau \tau$ channel SBI posterior using the counts--energy histogram
summary statistic. The trained posterior was conditioned separately on $R=100$ \texttt{AEGIS} test-data realizations
generated at
$\boldsymbol{\theta}_{\mathrm{test}}
=(A_{\mathrm{DM}}^{\rm test},A_{\mathrm{BG}}^{\rm test},M_{\mathrm{DM}}^{\rm test})=(200,1,200\,\mathrm{GeV})$.
For each $p$-level contour of the posterior, $k$ is the number of test realizations for which $\boldsymbol{\theta}_{\mathrm{test}}$ was inside the $p$-level contour.
When $k$ is modeled as a binomial random variable $k\sim\operatorname{Binomial}(R,p)$, then the theoretical mean is
$\langle k \rangle=Rp$ and theoretical standard deviation is $\sigma_k=\sqrt{Rp(1-p)}$.
The observed pulls are computed as the deviation of $k$ in terms of $\sigma_k$ away from $\langle k \rangle$, and are consistent with
the expected statistical fluctuations of a calibrated posterior.}
    \label{tab:coverage-tau-channel-3params-counts-energy}
\end{table*}

\subsection{\texorpdfstring{Inferring $A_{\rm DM}$ and $A_{\rm BG}$ for the $\bar b b$ channel}{Inferring A\_DM and A\_BG for the b-bar b channel}}
\label{sec:b_2param}

We now consider the case in which dark matter annihilates to the $\bar b b$ final state.  For this 
analysis, we fix the dark matter mass at $M_{\rm DM} = 50~\gev$, since in this case the photon spectrum 
produced by dark matter annihilation is very similar to that of the Poisson-distributed background model
(see the right panel of Fig.~\ref{fig:spectra}).   The neural networks were trained using \(h=13\,992\)
simulations in which the parameters were allowed to vary within the ranges 
\(A_{\rm DM}\in[10^{-12},12]\) and 
    \(A_{\rm BG}\in[0.98,1.03]\).

In \BCK{} it was found that it was difficult for ABC to distinguish the contributions of the 
different sources in this scenario, since the spectra of the two sources are so similar.  In particular, 
the posterior estimate obtained from ABC using energy information had larger uncertainties than the 
posterior estimate obtained without energy information (using only the photon counts in pixels).  Of course,  
the exact posterior including energy information should, on average, give constraints at least as tight as the 
exact posterior without energy information.  But ABC did a poorer job of using the  
counts--energy histogram to estimate the exact posterior than it did of using the 
counts-only histogram.  
This difficulty is likely due to the ABC architecture, which requires a very large amount of simulated data in order for 
the estimated energy-dependent posterior to converge to the exact energy-dependent posterior.  We would 
like to see if NPE provides an improvement in estimating the energy-dependent posterior.

  The first summary 
statistic used was the counts-only histogram.  We use \(N_C = 27\) linearly spaced pixel count bins, with \(C_{\rm max} = 320\). One of the \(N_C = 27\) features of the histogram was found to be constant across all simulations, and hence the remaining 26 features were retained for training the network.

The second summary statistic used was the counts--energy histogram with \(N_E = 10\) logarithmically 
spaced energy bins between 1 and 100~GeV.  We use \(N_C = 15\) linearly spaced pixel count bins, with 
an energy-dependent upper limit using \(\boldsymbol{C_{\rm max}} = \left[140,\,
105,\,
62,\,
35,\,
24,\,
14,\,
12,\,
9,\,
8,\,
6
\right]\). 
Of the \(N_C\times N_E = 150\) features of the histogram, 28 were found to be constant across all simulations, and hence the remaining 122 features were retained for training the network.

\begin{figure}
    \centering
    \includegraphics[scale = 0.5]{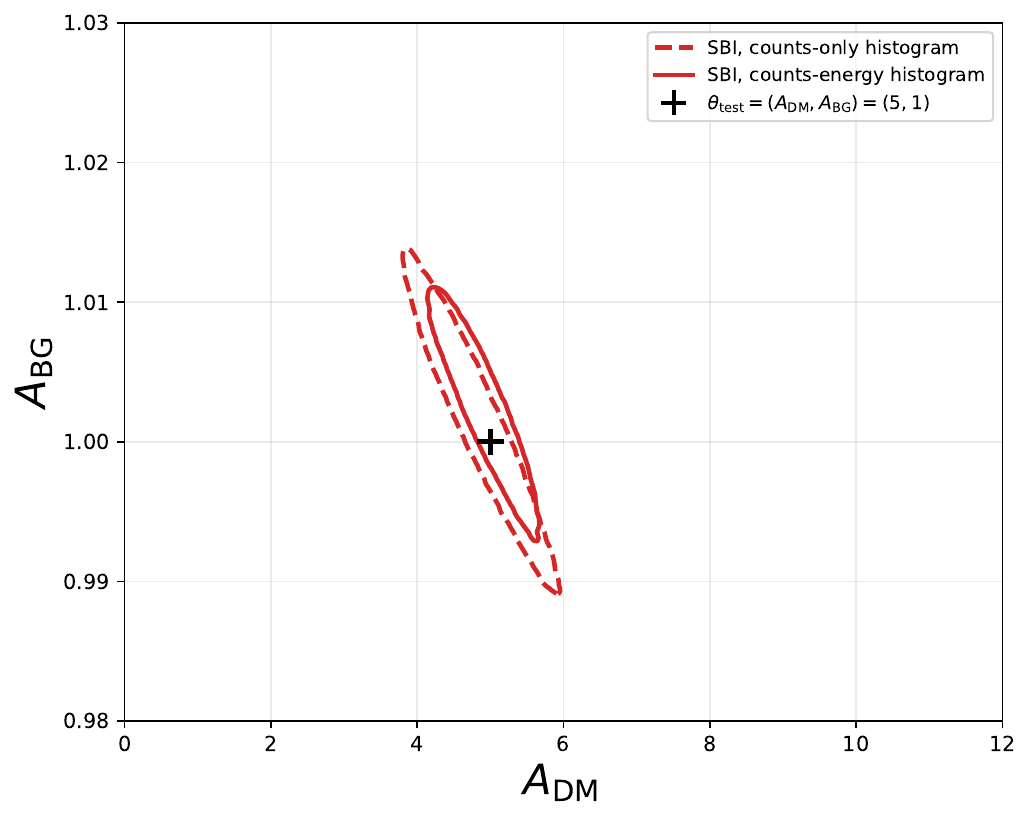}
    \caption{The 95\% credible contours of the SBI posterior for the two-parameter \(\bar b b\) channel model, using the
    counts-only histogram (dashed) and the counts--energy histogram (solid) as the summary statistic. Both
    posteriors are conditioned on the same \texttt{AEGIS} test realization, chosen at random from the 100
    realizations used in Table~\ref{tab:posterior_moments_b_2param}. These were generated at
    \(\boldsymbol{\theta}_{\mathrm{test}}=(A_{\mathrm{DM}}^{\mathrm{test}},A_{\mathrm{BG}}^{\mathrm{test}})=(5,1)\)
    (cross), with \(M_{\mathrm{DM}}=50\,\mathrm{GeV}\) fixed.}
    \label{fig:Comparison_two_sbi_posterior_contours_b_channel}
\end{figure}

We first generate 100 test data sets with \texttt{AEGIS}, assuming a true model given by the parameter 
choice $A_{\rm DM} = 5$, $A_{\rm BG} =1$.
Each data set is analyzed by a network which has been trained 
with the counts--energy histograms, and in parallel, by a network which has been trained with the counts-only histograms, with 
each network producing an estimated posterior distribution.
We then obtain the mean and variance of the marginalized posterior distribution of each parameter.  
We present $\bar{\mu}$ and $\sigma_{\rm RMS}$, together with their standard errors, for each parameter
in the lower rows of Table~\ref{tab:posterior_moments_b_2param}.
For $A_{\rm BG}$, $\bar{\mu}$ lies about two standard errors above the true value.  Even so, the coverage of
this posterior, determined as in Sec.~\ref{sec:tau_2param} and given in
Table~\ref{tab:Coverage b-channel 2-params counts-energy}, is consistent with the expected $68\%$ and $95\%$ levels,
so this offset does not affect the reliability of the credible regions.
We then perform a similar analysis, using the counts-only histogram as a summary statistic. 
In the upper rows of Table~\ref{tab:posterior_moments_b_2param} we present 
$\bar{\mu}$ and $\sigma_{\rm RMS}$, together with their standard errors, for each parameter.
Using energy information reduces $\sigma_{\rm RMS}$ by about 25\% for $A_{\rm DM}$ and 22\% for $A_{\rm BG}$,
in contrast to the ABC result described above.
Figure~\ref{fig:Comparison_two_sbi_posterior_contours_b_channel} compares the 95\% contours of the counts-only
and counts--energy posteriors for one of the 100 test data sets, chosen at random.

We thus see that, even if the sources which contribute to the DGRB have similar spectra, the use 
of energy information can allow one to obtain tighter constraints on the composition of the DGRB 
than can be obtained from just the non-Poissonianity of the photon counts-in-pixels distribution.  
However, it is computationally intractable to obtain the exact posterior when including energy information, 
and even the posterior estimation technique of ABC does not provide 
any significant improvement, given practical limits on how much simulated data can be generated
(see Appendix A of \BCK{}).
In contrast, the technique of NPE can provide significant improvement in parameter 
constraints.

\begin{table*}
 \centering
 \renewcommand{\arraystretch}{1.35}
 \begin{tabular}{|p{0.08\textwidth}|p{0.12\textwidth}|p{0.13\textwidth}|p{0.16\textwidth}|p{0.15\textwidth}|p{0.18\textwidth}|}
 \hline
 $j$ & $\theta_{\mathrm{test},j}$ & $\bar{\mu}_j-\theta_{\mathrm{test},j}$ & $\mathrm{SE}(\bar{\mu}_j)$ & $\sigma_{\text{RMS},j}$ & $\mathrm{SE}(\sigma_{\mathrm{RMS},j})$ \\
 \hline
 \multicolumn{6}{|l|}{\textit{Counts-only histogram}} \\
 \hline
 $A_{\rm DM}$ & 5 & $-0.051$ & 0.050 & 0.4460 & $5.1 \times 10^{-3}$ \\
 \hline
 $A_{\rm BG}$ & 1 & $+6.8 \times 10^{-4}$ & $5.7 \times 10^{-4}$ & $4.991 \times 10^{-3}$ & $5.3 \times 10^{-5}$ \\
 \hline
 \multicolumn{6}{|l|}{\textit{Counts--energy histogram}} \\
 \hline
 $A_{\rm DM}$ & 5 & $-0.038$ & 0.030 & 0.3329 & $3.7 \times 10^{-3}$ \\
 \hline
 $A_{\rm BG}$ & 1 & $+7.1 \times 10^{-4}$ & $3.5 \times 10^{-4}$ & $3.871 \times 10^{-3}$ & $3.3 \times 10^{-5}$ \\
 \hline
 \end{tabular}
 \caption{Posterior-moment summary for the two-parameter \(\bar b b\) channel SBI
 	posterior, using the counts-only histogram (upper rows) and the counts--energy histogram (lower rows) as the
 	summary statistic. In both cases the trained
 	posterior was conditioned separately on \(R=100\) \texttt{AEGIS} test-data
 	realizations generated at
 	\(\boldsymbol{\theta}_{\mathrm{test}}
 	=(A_{\mathrm{DM}}^{\mathrm{test}},A_{\mathrm{BG}}^{\mathrm{test}})
 	=(5,1)\), with \(M_{\mathrm{DM}}=50\,\mathrm{GeV}\) fixed. Each raw counts--energy histogram contained 150
 	features. Of these, 28 were constant features and were dropped, leaving 122 features for posterior conditioning.
 	For each conditioned two-parameter posterior, \(N=50\,000\) joint samples of
 	\(\boldsymbol{\theta} \equiv (A_{\mathrm{DM}},A_{\mathrm{BG}})\) were drawn.
 	The quantities \(\bar{\mu}_j\) and \(\sigma_{\text{RMS},j}\) and their standard errors are defined in
 	Eqs.~(\ref{eq:mubar_sigmarms}) and (\ref{eq:standard_errors}).
 }
 \label{tab:posterior_moments_b_2param}
\end{table*}

\begin{table*}
		\centering
		\renewcommand{\arraystretch}{1.35}
		\begin{tabular}{|p{0.18\textwidth}|
				p{0.15\textwidth}|
				p{0.16\textwidth}|
				p{0.18\textwidth}|
				p{0.15\textwidth}|}
			\hline
			$\boldsymbol{\theta}_{\mathrm{test}}$ inside $\boldsymbol{p}$-region
			& \begin{tabular}{c}\# out of\\$R=100$\\ realizations\\ $\boldsymbol{k}$\end{tabular}
			& \begin{tabular}{c}Theoretical\\ mean of $k$:\\$\boldsymbol{\langle k \rangle}=Rp$\end{tabular}
			& \begin{tabular}{c}Theoretical std\\deviation of $k$:\\$\boldsymbol{\sigma_k}=\sqrt{Rp(1-p)}$\end{tabular}
			& \begin{tabular}{c}Pull\\$(k-\langle k \rangle)/\sigma_k$ \end{tabular}\\
			\hline
			$p=68\%$ & 61 & 68 & 4.66 & $-1.50$ \\
			$p=95\%$ & 96 & 95 & 2.18 & $+0.46$ \\
			\hline
		\end{tabular}
		\caption{Empirical coverage analysis of the
two-parameter $\bar b b$ channel SBI posterior using the counts--energy histogram
summary statistic. The trained posterior was conditioned separately on $R=100$ \texttt{AEGIS} test-data realizations
generated at
$\boldsymbol{\theta}_{\mathrm{test}}
=(A_{\mathrm{DM}}^{\rm test},A_{\mathrm{BG}}^{\rm test})=(5,1)$,
with $M_{\mathrm{DM}}=50\,\mathrm{GeV}$ fixed.
For each $p$-level contour of the posterior, $k$ is the number of test realizations for which $\boldsymbol{\theta}_{\mathrm{test}}$ was inside the $p$-level contour.
When $k$ is modeled as a binomial random variable $k\sim\operatorname{Binomial}(R,p)$, then the theoretical mean is
$\langle k \rangle=Rp$ and theoretical standard deviation is $\sigma_k=\sqrt{Rp(1-p)}$.
The observed pulls are computed as the deviation of $k$ in terms of $\sigma_k$ away from $\langle k \rangle$, and are consistent with
the expected statistical fluctuations of a calibrated posterior.}
        \label{tab:Coverage b-channel 2-params counts-energy}
	\end{table*}

\section{Conclusion}
\label{sec:Conclusion}

We have introduced \texttt{AEGIS}, a public code that generates simulated gamma-ray data from a description of the
source populations, and used it with NPE in a mock analysis of the DGRB.  The mock data contain a
Poisson-distributed background and non-Poisson emission from dark matter annihilation in MW subhalos.  Following
\BCK{}, we considered annihilation to $\bar \tau \tau$ with $M_{\rm DM} = 200~\gev$ and to $\bar b b$ with
$M_{\rm DM} = 50~\gev$.  In the second case the dark matter and background spectra are very similar.  As a check of
\texttt{AEGIS}, we compared the photon count distribution of its maps with an exact calculation for a single energy
bin and found good agreement.

For each model we trained a network once and applied it to 100 independent \texttt{AEGIS} test realizations
generated at the same parameter point.  The averages of the posterior means agree with the true parameter
values, so the estimated posteriors show no significant bias.  For the counts--energy posteriors, the true
parameters lie inside the 68\% and 95\% credible regions in close to 68\% and 95\% of the realizations,
respectively, in all three cases, so the quoted uncertainties are reliable.  For the $\bar \tau \tau$ channel, energy information reduces the posterior
widths by a factor of about 3, and it allows $M_{\rm DM}$ to be inferred together with the two amplitudes, with
$\sigma_{\rm RMS} = 3.8~\gev$.  For the $\bar b b$ channel, energy information reduces the widths by about 25\% for
$A_{\rm DM}$ and 22\% for $A_{\rm BG}$.

Compared with the ABC analysis of \BCK{}, which used a similar mock setup, NPE gives tighter constraints.  For the
three-parameter $\bar \tau \tau$ model, the marginal ABC posteriors for the single mock data set analyzed in \BCK{}
are about 6, 2 and 6 times broader than our $\sigma_{\rm RMS}$ for $A_{\rm DM}$, $A_{\rm BG}$ and $M_{\rm DM}$, respectively.
For the $\bar b b$ channel, where the spectra produced by dark matter subhalos and the Poisson-distributed background 
are similar, \BCK{} found that adding energy information made the
ABC posterior somewhat broader, which they attributed to less efficient sampling with
the higher-dimensional summary statistic.  With NPE, a counts--energy histogram of the same size (10 energy bins
and 15 count bins) tightens the constraints.  NPE is also amortized.  Once the network is trained, the posterior for
a new data set is obtained without further simulations.  This made it practical to analyze 100 test realizations
for each model and to check both bias and coverage, which was not done for the ABC posteriors in \BCK{}.  
In \BCK{}, production of each posterior distribution using ABC required drawing 20\,000 mock data samples.
Each posterior in our NPE analysis was produced by a network trained with $\sim 14\,000$ mock data sets.  We thus see 
that NPE is able to improve on the performance provided by ABC with fewer computational resources.

Our mock analysis made simplifications chosen to match \BCK{}.  We took the subhalo distribution along every line
of sight to be that found $40^\circ$ from the GC, so that the photon count distribution is the same in every pixel
and the counts from all pixels can be combined into a single histogram.  In reality the number of subhalos along a
line of sight, and hence their emission, decreases with angle from the GC.  \texttt{AEGIS} can generate this
direction-dependent population, and a summary statistic that keeps some angular information, such as separate
histograms in rings at different angles from the GC, could make use of it.  We also included only MW subhalos.
Annihilation in dark matter halos throughout the rest of the universe would add a nearly isotropic flux with a
redshifted spectrum, whose amplitude depends on the same particle physics parameters together with the uncertain
abundance and structure of those halos.  The next step is to include this extragalactic dark matter emission, to
replace the single Poisson-distributed background with models of the source classes discussed in the introduction,
such as blazars, mAGNs and SFGs, each with its own luminosity function, redshift distribution and spectrum, and to
apply the method to Fermi-LAT data.  Since \texttt{AEGIS} already accounts for redshift, all of these populations
can be simulated with the same code.  Cross-correlating the gamma-ray sky with tracers of large-scale structure, such
as galaxy catalogs and weak lensing maps, provides further information on the extragalactic contributions, including
dark matter annihilation~\cite{Ando:2013xwa,Paopiamsap:2023uuo,DES:2025ulp}, and could be combined with the pixel
count statistics used here in a future analysis.

\begin{acknowledgments}
We are grateful to Roland Crocker for useful discussions.
We are also grateful to Jack Runburg for early contributions to the 
\texttt{AEGIS} code.
We used OpenAI's ChatGPT and Codex to assist with coding. The authors take full responsibility for the results in this article.
KC is supported in part by NASA grant \#22-FERMI22-0011.
JK is supported in part by DOE grant DE-SC0010504.
\end{acknowledgments}

\clearpage
\appendix

\section{Standard errors of \texorpdfstring{$\bar{\mu}_j$ and $\sigma_{{\rm RMS},j}$}{the posterior moment averages}}
\label{app:standard_errors}

Here we derive the standard errors in Eq.~(\ref{eq:standard_errors}).  We consider a single parameter and drop the
subscript $j$.  The $R$ test data sets are independent realizations generated at the same model point, so the pairs
$(\mu_i, \sigma_i)$, with $i = 1, \ldots, R$, are independent draws from a common distribution.  Any Monte Carlo
noise from estimating $\mu_i$ and $\sigma_i$ from a finite number of posterior samples is part of this distribution,
so it is automatically included in the standard errors below.

We first consider $\bar{\mu}$.  Since the $\mu_i$ are independent with a common variance ${\rm Var}(\mu)$,
\begin{equation}
{\rm Var}(\bar{\mu}) = \frac{1}{R^2}\sum_{i=1}^{R}{\rm Var}(\mu_i) = \frac{{\rm Var}(\mu)}{R} .
\end{equation}
An unbiased estimate of ${\rm Var}(\mu)$ is the sample variance
\begin{equation}
s_\mu^2 = \frac{1}{R-1}\sum_{i=1}^{R}(\mu_i-\bar{\mu})^2 ,
\end{equation}
where the factor $R-1$ rather than $R$ accounts for $\bar{\mu}$ being estimated from the same data.  Replacing
${\rm Var}(\mu)$ by $s_\mu^2$ gives
\begin{equation}
{\rm SE}(\bar{\mu}) = \left[ \frac{s_\mu^2}{R} \right]^{1/2}
= \left[ \frac{1}{R(R-1)} \sum_{i=1}^{R}(\mu_i-\bar{\mu})^2 \right]^{1/2} ,
\end{equation}
which is the first line of Eq.~(\ref{eq:standard_errors}).

We now consider $\sigma_{\rm RMS}$.  We define $v_i \equiv \sigma_i^2$, so that
$\sigma_{\rm RMS}^2 = \bar{v} = R^{-1}\sum_{i=1}^{R} v_i$ is the sample mean of the $v_i$.  Applying the result above
to the $v_i$ gives
\begin{equation}
{\rm SE}(\bar{v}) = \left[ \frac{1}{R(R-1)} \sum_{i=1}^{R}(\sigma_i^2-\sigma_{\rm RMS}^2)^2 \right]^{1/2} .
\label{eq:se_vbar}
\end{equation}
We then have $\sigma_{\rm RMS} = g(\bar{v})$, with $g(v) = v^{1/2}$.  Expanding $g$ to first order about the
expectation value $\langle v \rangle$ of $\bar{v}$,
\begin{equation}
g(\bar{v}) \approx g(\langle v \rangle) + g'(\langle v \rangle)\,(\bar{v} - \langle v \rangle) ,
\end{equation}
so that ${\rm Var}(\sigma_{\rm RMS}) \approx [g'(\langle v \rangle)]^2\,{\rm Var}(\bar{v})$, with
$g'(v) = 1/(2v^{1/2})$.  Evaluating $g'$ at the estimate $\bar{v} = \sigma_{\rm RMS}^2$ and using
Eq.~(\ref{eq:se_vbar}) gives
\begin{equation}
{\rm SE}(\sigma_{\rm RMS}) \approx \frac{{\rm SE}(\bar{v})}{2\sigma_{\rm RMS}}
= \frac{1}{2\sigma_{\rm RMS}} \left[ \frac{1}{R(R-1)} \sum_{i=1}^{R}(\sigma_i^2-\sigma_{\rm RMS}^2)^2 \right]^{1/2} ,
\end{equation}
which is the second line of Eq.~(\ref{eq:standard_errors}).  The neglected higher-order terms give relative
corrections of order $[{\rm SE}(\bar{v})/\bar{v}]^2 \approx [2\,{\rm SE}(\sigma_{\rm RMS})/\sigma_{\rm RMS}]^2$.  For
all the entries in Tables~\ref{tab:posterior_moments_tau_2param} and \ref{tab:posterior_moments_b_2param}, ${\rm SE}(\sigma_{\rm RMS})/\sigma_{\rm RMS}$ is
below 3\%, so these corrections are below 1\%.

\section{Neural network hyperparameters}
\label{app:network_hyperparameters}

When the user trains the network,  the network architecture and training hyperparameters can be fine-tuned to minimize the loss function \(\mathcal{J}(\boldsymbol{\phi})\). Below are some of the hyperparameters that were explicitly fine-tuned using  the \texttt{sbi} package.

\begin{itemize}
    \item \texttt{training\_batch\_size}: Number of simulated parameter--summary statistic \((\boldsymbol{\theta}_i,d_i)\) pairs used to compute each gradient update. This affects the stability and convergence of the learned posterior.

    \item \texttt{learning\_rate}: Controls the step size of the Adam optimizer when updating the network parameters. It controls the rate of convergence towards the posterior approximation, with excessively large values potentially destabilizing training.

    \item \texttt{validation\_fraction}: Fraction of simulated data sets \((\boldsymbol{\theta}_i,d_i)\) reserved for evaluating the loss function, providing an indicator of overfitting. It also affects the amount of training data available to learn the posterior.

    \item \texttt{stop\_after\_epochs}: Number of consecutive epochs without improvement in validation loss before training is stopped. It controls the balance between insufficient training and overfitting, thereby affecting posterior accuracy and generalization.

    \item \texttt{clip\_max\_norm}: Maximum permitted norm of the loss gradient. It limits excessively large gradient updates that could destabilize training and degrade the posterior approximation.

    \item \texttt{hidden\_features}: Number of neurons in each hidden layer of the conditioner networks. Increasing it allows the conditioner networks to represent more complex posterior structures, but increases the risk of overfitting.

    \item \texttt{num\_blocks}: Number of residual blocks within each conditioner network. It controls the depth of the conditioner networks. Increasing it allows the conditioner networks to learn more complex dependencies governing the shape of the posterior.

    \item \texttt{num\_transforms}: Number of sequential invertible transformations composing the neural spline flow. Increasing it allows the posterior approximation to capture more complex global geometries, including curved correlations and multimodality.

    \item \texttt{num\_bins}: Number of intervals defining each monotonic rational-quadratic spline. Increasing it allows the posterior approximation to resolve finer local features like sharp peaks.

    \item \texttt{dropout\_probability}: Probability of randomly deactivating hidden neurons during training, providing explicit regularization. Increasing it can reduce overfitting but can produce an excessively smooth posterior if the regularization is too strong.

    \item \texttt{z\_score\_x="independent"}: Standardizes (z-scores) each feature of the summary statistic \(d\) independently by subtracting its mean and dividing by its standard deviation.
    The mean and standard deviation are calculated
from the training set alone but are then used
to standardize both the training set and the validation set. This improves numerical conditioning during training, helping the network learn the dependence of the posterior on the summary statistics.

    \item \texttt{z\_score\_theta="independent"}:  Same as \texttt{z\_score\_x}, but applied to the parameter vector \(\boldsymbol{\theta}\).  It improves numerical conditioning across physical parameters with different numerical scales, facilitating accurate learning of their joint posterior.
\end{itemize}

Tables~\ref{tab:variable_sbi_training_hyperparameters} and \ref{tab:constant_sbi_training_hyperparameters} show the values of the network architecture and training hyperparameters used to train the neural network to generate the posterior approximation to \(p(\boldsymbol{\theta} \mid d)\), which was then used to generate the results in Sec.~\ref{sec:Results}. While Table~\ref{tab:variable_sbi_training_hyperparameters} shows the hyperparameters that were varied across the five cases described in Sec.~\ref{sec:Results}, Table~\ref{tab:constant_sbi_training_hyperparameters} shows the hyperparameters that were held fixed across the five cases.
\begin{table*}[t]
\centering
\begingroup
\setlength{\tabcolsep}{3pt}
\renewcommand{\arraystretch}{1.35}
\small
\resizebox{\textwidth}{!}{%
\begin{tabular}{|c|c|l|*{8}{c|}}
\hline
Channel & Parameters & {\shortstack{Summary\\statistic}} &
{\scriptsize\shortstack{\texttt{training\_}\\\texttt{batch\_size}}} &
{\scriptsize\shortstack{\texttt{learning\_}\\\texttt{rate}}} &
{\scriptsize\shortstack{\texttt{validation\_}\\\texttt{fraction}}} &
{\scriptsize\shortstack{\texttt{stop\_after\_}\\\texttt{epochs}}} &
{\scriptsize\shortstack{\texttt{clip\_max\_}\\\texttt{norm}}} &
{\scriptsize\shortstack{\texttt{hidden\_}\\\texttt{features}}} &
{\scriptsize\shortstack{\texttt{num\_}\\\texttt{transforms}}} &
{\scriptsize\shortstack{\texttt{dropout\_}\\\texttt{probability}}} \\
\hline
$\bar \tau \tau$ & 2 & counts-only & 256 & $2\times10^{-4}$ & 0.10 & 20 & 5.0 & 64 & 6 & 0.20 \\
\hline
$\bar \tau \tau$ & 2 & counts--energy & 256 & $2\times10^{-4}$ & 0.10 & 20 & 5.0 & 64 & 6 & 0.20 \\
\hline
$\bar \tau \tau$ & 3 & counts--energy & 128 & $1.5\times10^{-4}$ & 0.15 & 15 & 3.0 & 6 & 2 & 0.35 \\
\hline
$\bar b b$ & 2 & counts-only & 256 & $2\times10^{-4}$ & 0.10 & 20 & 5.0 & 64 & 6 & 0.20 \\
\hline
$\bar b b$ & 2 & counts--energy & 256 & $2\times10^{-4}$ & 0.10 & 15 & 5.0 & 32 & 4 & 0.35 \\
\hline
\end{tabular}%
}
\endgroup
\caption{Case-dependent architecture and training hyperparameters used for neural posterior estimation in the $\bar \tau \tau$ and $\bar b b$ channel cases, using counts-only or counts--energy histogram summary statistics.}
\label{tab:variable_sbi_training_hyperparameters}
\end{table*}
\begin{table*}[t]
\centering
\begingroup
\renewcommand{\arraystretch}{1.35}
\setlength{\tabcolsep}{8pt}
\begin{tabular}{|c|c|c|c|}
\hline
\texttt{num\_blocks} &
\texttt{num\_bins} &
\texttt{z\_score\_x} &
\texttt{z\_score\_theta} \\
\hline
2 & 8 & \texttt{independent} & \texttt{independent} \\
\hline
\end{tabular}
\endgroup
\caption{Architecture and training hyperparameters held constant across all five cases in Table~\ref{tab:variable_sbi_training_hyperparameters}.}
\label{tab:constant_sbi_training_hyperparameters}
\end{table*}

\bibliography{thebib}

\end{document}